\documentclass[onecolumn, apj, numberedappendix]{openjournal}

\usepackage{xcolor}
\usepackage{textgreek}
\usepackage[utf8]{inputenc}
\usepackage[english]{babel}

\usepackage{hyperref}
\hypersetup{
    unicode, 
    colorlinks=true,
    linkcolor=linkcolor,
    citecolor=linkcolor,
    filecolor=linkcolor,
    urlcolor=linkcolor,
}
\usepackage{color,colortbl}
\definecolor{linkcolor}{rgb}{0.0, 0.0, 0.85} 
\usepackage{tensind}
\tensordelimiter{?}
\DeclareGraphicsExtensions{.bmp,.png,.jpg,.pdf}
\usepackage{verbatim}
\usepackage[normalem]{ulem}
\usepackage{orcidlink}
\usepackage{soul}
\usepackage[inline]{enumitem}
\usepackage{graphicx}
\usepackage{amsmath}
\usepackage{hyperref}
\usepackage{multirow}
\usepackage{url}
\usepackage{booktabs}
\usepackage{amssymb}
\usepackage{enumitem}

\graphicspath{ {./figs/} }
\begin{document}
\title{READ{\scshape\lowercase{it}}: Rapid and Efficient Attention-based Distillation for Irregularly Sampled Light Curves}

\author{Torsha Majumder\orcidlink{0009-0007-1309-3276}}
\email{torsha.majumder.work@gmail.com}
\affiliation{Independent Researcher, India}

\begin{abstract}
Next-generation surveys like the Vera C. Rubin Observatory (LSST) will generate petabytes of data over the next decade, producing tens of terabytes each night, yet self-supervised learning often demands prohibitive compute. We introduce \texttt{READit}, an attention-based foundation model optimized via student--teacher self-distillation for asynchronous, multi-band light curves. Pre-trained on $\sim 2.1$ million Zwicky Transient Facility (ZTF) light curves, \texttt{READit} converges in 11 epochs ($\approx 15$ GPU-hours), while controlled ablations confirm a $19.9\times$ wall-clock speedup ($95.0\%$ compute reduction) over contrastive objectives. This design pairs \textit{Temporal Anchoring} and hybrid multi-crop views with physics-informed augmentations, utilizing linear memory scaling to elevate representation quality. \texttt{READit} outperforms astronomical foundation models, general time-series architectures, and classical baselines on 12-class classification, while maintaining strong zero-leakage performance on the human-vetted \textsc{StarEmbed} catalog. Moreover, \texttt{READit} exhibits high low-data label efficiency, clusters unseen classes, and surpasses prior multi-band baselines in zero-shot and few-shot transfer to simulated LSST data (PLAsTiCC). Consequently, \texttt{READit} establishes a sustainable, ``Green AI'' foundation model for survey-scale time-domain discovery.
\end{abstract}


\maketitle

\section{Introduction}
\label{sec:intro}

The current era of time-domain astronomy is undergoing a paradigm shift driven by high-cadence, wide-field surveys. Next-generation facilities, most notably the Vera C. Rubin Observatory \citep[conducting the Legacy Survey of Space and Time; LSST;][]{lsst}, will accumulate petabyte-scale volumes of data over the coming decade, generating tens of terabytes per night. Extracting meaningful scientific discoveries from this unprecedented data deluge is fundamentally bottlenecked by the scarcity of human-annotated labels and the prohibitive cost of spectroscopic follow-up. To fully leverage these vast observational archives, the astronomical community has increasingly adopted self-supervised learning (SSL) to extract robust, generalizable features directly from raw, unannotated light curves.

Recent foundational efforts have successfully adapted the Transformer architecture \citep{attention} for astronomical time-series. Frameworks like ASTROMER \citep{astromer, astromer2} demonstrated the efficacy of attention mechanisms on single-band light curves, while Astra-CLR \citep{astraclr} pioneered the use of masked attention to generate multi-scale temporal ``views'' adapted from the multi-crop paradigm. Concurrently, advancements in computer vision---specifically self-distillation frameworks like DINO \citep{dino}---have demonstrated that pairing this multi-crop strategy with a teacher-student objective yields highly robust representations while bypassing the computational bottlenecks associated with negative pairs. Building upon the intersection of these milestones, we seek to address the computational overhead of large-scale pre-training. Scaling multi-band architectures to survey-level datasets currently demands exhaustive pre-training cycles, highlighting an urgent need for compute-efficient, domain-optimized solutions.

To address this, we introduce \texttt{READit} (\textbf{R}apid and \textbf{E}fficient \textbf{A}ttention-based \textbf{D}istillation for \textbf{I}rregularly Sampled Ligh\textbf{t} Curves), pre-trained on $\sim 2.1$ million unlabeled multi-band light curves from the Zwicky Transient Facility \citep[ZTF;][]{Bellm_ZTF_2019} Zubercal Data Release 16. Our core technical innovation balances cost-effectiveness with competitive representation quality: self-distillation drives rapid convergence ($\approx 15$ GPU-hours) with linear memory scaling, while \textit{Temporal Anchoring}, aggressive multi-scale cropping, and physics-informed augmentations elevate the representational ceiling. Consequently, \texttt{READit} demonstrates strong label efficiency, robust out-of-distribution generalization, and competitive performance across downstream classification and \textsc{StarEmbed} benchmarks, establishing a compute-efficient foundation model for astronomical discovery.

\section{Related Work}
\label{sec:related_work}

Recent advances in astronomical foundation models increasingly leverage multimodal data to capture rich astrophysical context across heterogeneous observations. Architectures such as AstroM$^3$ \citep{astrom3}, MAVEN \citep{maven}, and AstroCLIP \citep{astroclip} employ cross-modal contrastive objectives to optimize a joint embedding space between photometric light curves and spectroscopic data. In the supervised domain, frameworks like ATAT \citep{atat} incorporate auxiliary tabular metadata (e.g., spectroscopic redshift and Milky Way extinction) directly alongside photometric sequences to guide representation learning. While these methods establish strong baselines, they inherently rely on observational regimes where rich multimodal or contextual metadata is readily accessible.

In regimes focusing strictly on raw photometric time-series, several powerful architectures have been developed. Operating on single-filter sequences, models such as FALCO \citep{zuo2026}, ASTROMER \citep{astromer, astromer2}, ASTRAFier \citep{gregory2026}, and StarCLR \citep{ding2026} extract localized temporal representations directly from isolated passbands. To capture multi-band dynamics, ATCAT \citep{atcat} implements multi-filter pre-training, while $t^2$ \citep{allam2024} utilizes Gaussian Process interpolation and 1D convolutions to project multi-filter light curves onto a uniform input representation. Exploring multi-view paradigms, Astra-CLR \citep{astraclr} leverages multi-scale temporal crops within a contrastive framework to capture scale-invariant features. While \citet{rui2026domain} explore multi-view learning via a Joint-Embedding Predictive Architecture (JEPA), their approach relies on latent predictive modeling. In contrast, non-predictive self-distillation across asynchronous multi-band observations remains largely unexplored.

In parallel, the broader machine learning community has advanced domain-agnostic foundation models for sequential data. Architectures including Chronos-2 \citep{ansari2025chronos2} and MOIRAI \citep{woo2024unified} demonstrate strong zero-shot generalization across diverse time-series disciplines. Evaluating these paradigms within time-domain astronomy, the StarEmbed benchmark \citep{li2025} systematically evaluates generic sequence models against domain-specific architectures, extending them to multi-filter settings via post-hoc embedding concatenation.

Building upon these advancements, \texttt{READit} performs purely self-supervised learning directly from raw, asynchronous multi-band photometry. Distinct from Astra-CLR's contrastive objective, stochastic views, and aggressive masking, \texttt{READit} pairs student--teacher self-distillation with \textit{Temporal Anchoring}, hybrid multi-scale views, and selective masking. This architecture bypasses negative-pair bottlenecks, predictive heads, and Gaussian Process interpolation \citep{allam2024}, establishing a sample-efficient, compute-sustainable foundation model for time-domain astronomy.

\begin{figure}[!t]
  \centering
  \includegraphics[width=\linewidth, trim=0.cm 0.cm 0.0cm 0.0cm, clip]{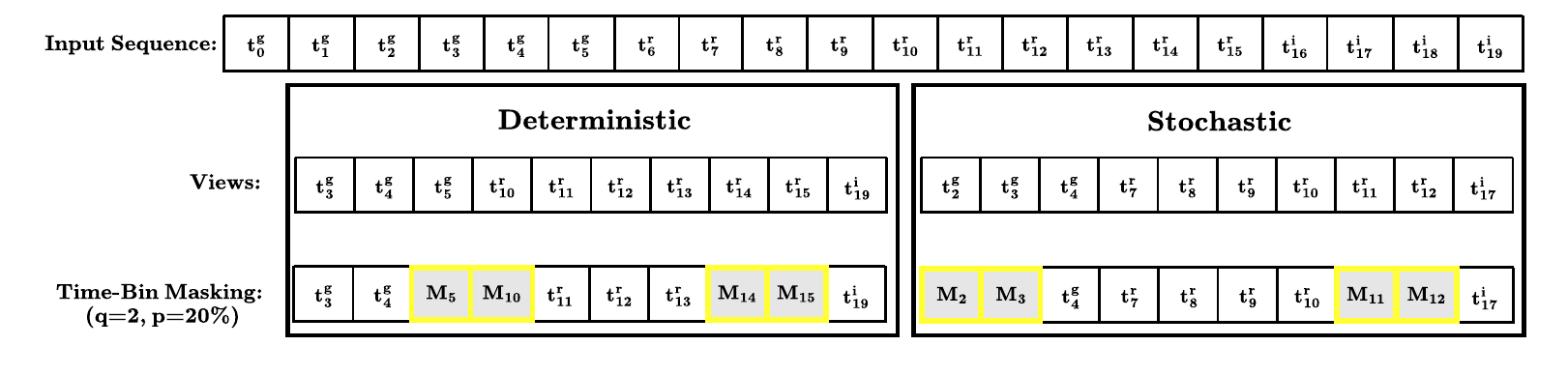}
  \vspace{-2mm}
  \caption{\textbf{Schematic of hierarchical multi-band windowing and time-bin masking.} To construct a fixed-length view ($l = 10$), continuous segments are extracted from each filter while preserving the survey's native cadence hierarchy ($D_r=6, D_g=3, D_i=1$). The deterministic strategy extracts fixed anchors (e.g., the `End' window), whereas the stochastic strategy samples random temporal windows (e.g., $[t_2^g \dots t_4^g]$, $[t_7^r \dots t_{12}^r]$, and $[t_{17}^i]$). Segments are concatenated in $[g, r, i]$ order. Additionally, dynamic time-bin masking ($q=2, p=20\%$) stochastically drops observations (e.g., masking positions $M_5$ and $M_{10}$) to simulate macroscopic instrumental or weather-induced observation gaps.}
  \label{fig:aug_views}
\end{figure}

\section{Method}
\label{sec:method}

\textbf{Light Curve Parameters.} A raw light curve $\mathcal{L}$ is defined as a sequence of $L$ discrete photometric observations sampled at irregular intervals across all available passbands: $\mathcal{L} = \{ (m_i, \sigma_i, t_i, \log\lambda_i) \}_{i=1}^L$. Here, $m_i$ denotes the apparent magnitude, $\sigma_i$ is the photometric uncertainty, $t_i$ is the observational epoch in Modified Julian Date (MJD), and $\log\lambda_i$ is the log-effective wavelength of the ZTF filter ($\lambda_{g}=4746.48\text{\AA}$, $\lambda_{r}=6366.38\text{\AA}$, $\lambda_{i}=7829.03\text{\AA}$). Each sequence undergoes a domain-specific preprocessing and augmentation pipeline to produce multi-scale views: Global Views (GVs) and Local Views (LVs).

\begin{figure}[!t]
  \centering
  \includegraphics[width=\linewidth, trim=0.cm 0.cm 0.0cm 0.0cm, clip]{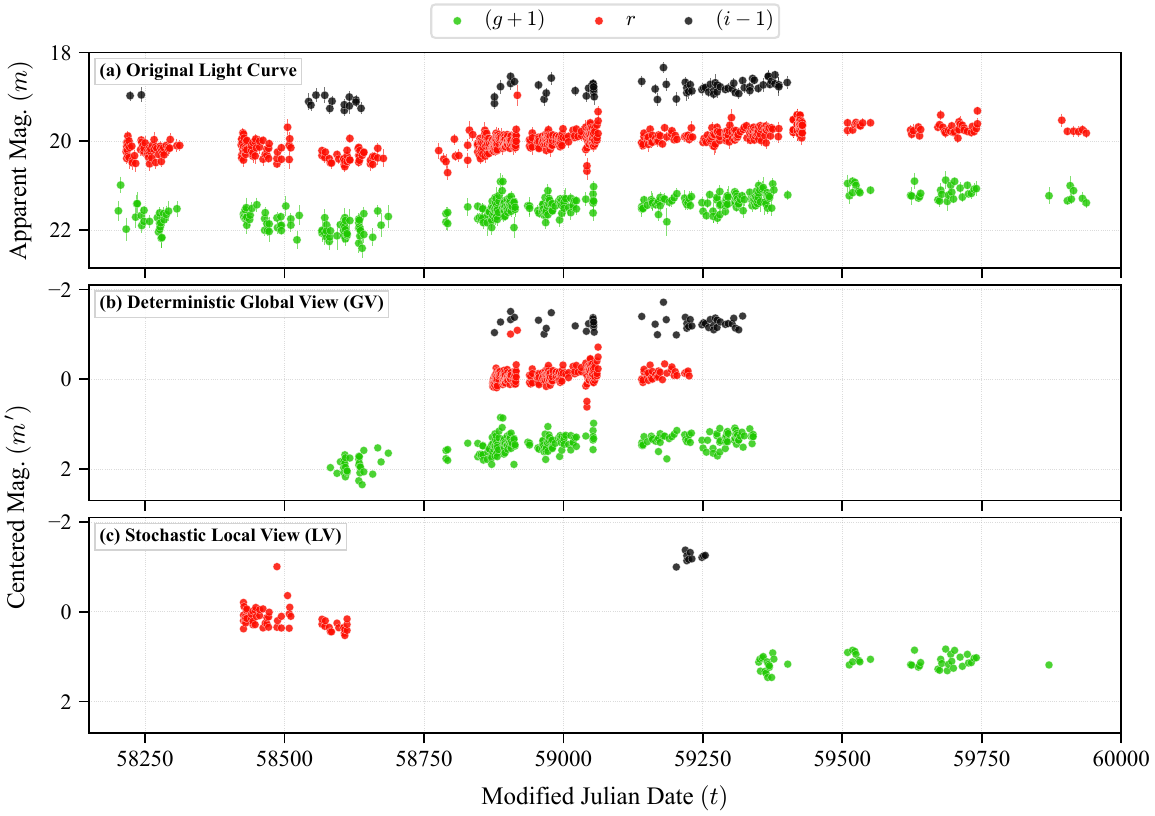}
  \vspace{-2mm}
  \caption{\textbf{Generation of multi-crop views via domain-specific data augmentations.} 
\textbf{(a)} The raw, unaugmented ZTF light curve of an Active Galactic Nucleus (AGN; Gaia DR3 ID 3445151224138710144, $\alpha=87.652289^\circ$, $\delta = +31.915072^\circ$), serving as the baseline prior to transformation. 
\textbf{(b)} A Deterministic Global View (GV) of length $l=600$ ($D_g=250, D_r=300, D_i=50$). Extracted via deterministic windowing to capture long-term temporal trends, this sequence is augmented with time-bin masking ($q=5, p=5\%$) and photometric outlier injection. 
\textbf{(c)} A Stochastic Local View (LV) of length $l=120$ ($D_g=50, D_r=60, D_i=10$). Sampled via stochastic temporal windowing to isolate short-term variations, this sequence is augmented with time-bin masking ($q=5, p=1\%$) alongside synthetic photometric outliers.}
  \label{fig:lightcurve_views}
\end{figure}

\subsection{Data Preprocessing and Augmentation}
\label{sub:data_aug}

Following \citet{astraclr}, we preprocess ZTF light curves while preserving the native survey cadence hierarchy ($r > g > i$). We restrict the pre-training data to sources with $\ge 200$ detections in both the $g$ and $r$ bands across 12 broad astronomical variability categories ($\ge 1{,}000$ sources per category), discarding all class labels during SSL pre-training. Detections are partitioned by filter ($g \to r \to i$) and sorted chronologically within each band. To preserve floating-point numerical precision, MJD epochs are shifted by $-58{,}000$ and cast to 32-bit floating-point tensors. To remove baseline brightness offsets while preserving relative variability amplitudes, we apply inverse-variance weighted centering prior to view generation. For a sequence of length $L$, the weighted mean $\bar{m}_w$ and centered magnitudes $m'_j$ are computed as:
\begin{equation} \label{eq:standardization}
\bar{m}_w = \frac{\sum_{j=1}^{L} w_j m_j}{\sum_{j=1}^{L} w_j}, \quad m'_j = m_j - \bar{m}_w, \quad \text{where } w_j = \sigma_j^{-2}.
\end{equation}

To learn multi-scale representations, we adapt the multi-crop paradigm \citep{swav, dino, astraclr} to extract Global Views (GVs) and Local Views (LVs), introducing key domain-specific innovations to stabilize self-distillation. Fixed-length temporal views ($l = D_g + D_r + D_i$) are constructed by extracting temporal windows per band, concatenating them in $[g, r, i]$ order while preserving the cadence hierarchy ($D_r > D_g > D_i$), and dynamically right-padding sparse bands. Crucially, rather than relying exclusively on stochastic cropping \citep{astraclr}, \texttt{READit} introduces \textit{Temporal Anchoring}: we sample three deterministic GVs fixed at the temporal start, middle, and end of the light curve. This ensures complete coverage of the object's morphological lifecycle (e.g., outburst peaks and quiescent phases), providing a stable global target for the Teacher network. Complementing these anchored GVs, we extract six hybrid LVs combining both deterministic sub-windows and stochastic crops (Figure~\ref{fig:aug_views}). Finally, to build invariance against observational artifacts, we inject Gaussian magnitude noise ($\epsilon \sim \mathcal{N}(0, \sigma_n^2)$, with $\sigma_n \in [0.0, 0.05]$) and synthetic photometric outliers calibrated to ZTF saturation thresholds, alongside dynamic time-bin masking \citep{rainbow, astraclr}. Unlike prior contrastive frameworks \citep{astraclr} that apply aggressive masking (e.g., dropping 50\% of detections), we apply time-bin masking selectively across specific views to simulate macroscopic cadence gaps as a soft regularizer without destabilizing self-distillation convergence. The complete transformation pipeline is depicted in Figure~\ref{fig:lightcurve_views}.

\subsection{Input Encoding and Self-Distillation Framework}
\label{sec:ssl_framework}

\paragraph{Continuous Input Embedding.}
To process an augmented view, each multi-band light curve is mapped into a sequence of composite latent representations $\mathbf{X} \in \mathbb{R}^{l \times d_{\text{model}}}$. Centered magnitudes $m'$ are linearly projected, while observational epochs $t$ (MJD) are mapped via a continuous-time sinusoidal positional encoding to natively accommodate non-uniform survey cadences. Rather than assigning discrete categorical filter embeddings or simple linear mappings, we project the continuous log-effective filter wavelength ($\log\lambda$) through a non-linear two-layer MLP with ReLU activation, capturing complex chromatic and wavelength relationships. As verified empirically (Appendix~\ref{app:ablations}), these continuous temporal and non-linear wavelength inductive biases consistently outperform discrete tokenizations and linear projections. The composite input sequence $\mathbf{X}$ is formed by the element-wise sum of these three embeddings.

\paragraph{Encoder Backbone and Masked Pooling.}
The composite sequence $\mathbf{X}$ is processed by a Transformer encoder \citep{attention, bert, astraclr}. To prevent right-padded tokens and bin-masked gaps from contaminating attention weights, we apply an additive attention mask $\mathbf{M}_{\text{attn}} \in \{0, -\infty\}^{l \times l}$ to the pre-softmax attention logits. The final contextualized token representations $\mathbf{Y} \in \mathbb{R}^{l \times d_{\text{model}}}$ are pooled into a single global vector $\mathbf{z} \in \mathbb{R}^{d_{\text{model}}}$ via a 1D Masked Global Average Pooling (GAP) layer:
\begin{equation}
\mathbf{z} = \left(\sum_{i=1}^l v_i\right)^{-1} \sum_{i=1}^l \mathbf{Y}_i v_i,
\end{equation}
where $v_i \in \{0, 1\}$ denotes a binary validity indicator ($v_i = 0$ for padded or masked positions).

\paragraph{Self-Supervised Distillation Objective.}
To optimize the backbone without human annotations, \texttt{READit} adopts a student--teacher self-distillation objective \citep{dino}. The training loss minimizes the cross-entropy between the predicted categorical distributions of multi-scale temporal views (GVs and LVs) originating from the same physical astronomical source. Full mathematical formulations of the asymmetric distillation loss, EMA parameter updates, and centering/sharpening dynamics are detailed in Appendix~\ref{app:dino_formulation}.

\begin{table}[!t]
\caption{Comprehensive Ablation Study evaluated on the \texttt{6K-Proxy}-dataset. The proposed configuration (A1) provides the optimal balance of physical grounding, training stability, and parameter efficiency. For full epoch-by-epoch loss and Linear Probing Macro-F1 dynamics, see Appendix~\ref{app:ablations}.}
\label{tab:ablations}
\centering
\small
\setlength{\tabcolsep}{3pt} 
\begin{tabular}{@{}lllr@{}}
\toprule
\textbf{Suite} & \textbf{ID} & \textbf{Configuration / Logic Tested} & \textbf{Peak Macro-F1} \\
\midrule
\textbf{Anchor} & \textbf{A1} & \textbf{Proposed (MJD, 9-view, Masking, GAP)} & $\mathbf{0.383 \pm 0.0065}$ \\
\midrule
\multirow{2}{*}{\textit{A: Augmentations}} 
 & A2 & No Time-Bin Masking & $0.370 \pm 0.0062$  \\
 & A3 & No Photometric Noise/Outliers & $0.370 \pm 0.0051$ \\
\midrule
\multirow{4}{*}{\textit{B: Inductive Bias}} 
 & B1 & Integer Index PE & $0.395 \pm 0.0051$ \textit{(Shortcut)} \\
 & B2 & Label Encoding for Filters & $0.378 \pm 0.0063$ \\
 & B3 & Linear Layer for Filters & $0.417 \pm 0.0055$ \textit{(Shortcut)} \\
 & B4 & [CLS] Token (instead of GAP) & $0.374\pm 0.0044$ \\
 & B5 & Stochastic Global Views & $0.378 \pm 0.0034$ \\
\midrule
\multirow{2}{*}{\textit{C: View Complexity}} 
 & C1 & 6 Views (2 Global + 4 Local) & $0.381 \pm 0.0026$ \\
 & C2 & 2 Views (2 Global + 0 Local) & $0.346 \pm 0.0066$ \\
\midrule
\textit{D: Scale} 
 & D1 & Medium Backbone ($L=6, d=384$) & $0.378 \pm 0.0061$ \\
\bottomrule
\end{tabular}
\end{table}

\section{Experiments and Results}
\subsection{Experimental Setup}
\label{sec:exp_setup}
\textbf{Data and Benchmarks.} We use multi-band ($g, r, i$) light curves from the Zwicky Transient Facility (ZTF; \citealt{Bellm_ZTF_2019}) Zubercal Data Release 16\footnote{\url{http://atua.caltech.edu/ZTF/Zubercal.html}}, cross-matched against the Gaia DR3 variability catalog \citep{GaiaCollaboration_GaiaDR3_2023, Rimoldini_GaiaVariability_2023}. Following \citet{astraclr} and our preprocessing protocol (Section~\ref{sub:data_aug}), our primary catalog comprises 2,593,567 light curves across 12 broad variability classes (\texttt{2.6M-Full}). We partition \texttt{2.6M-Full} into an 80\% training split ($2,073,458$ sources) for self-supervised pre-training (from which \texttt{26K-Proxy} is derived for scaling ablations) and an isolated 20\% validation pool from which \texttt{6K-Proxy} and \texttt{120K-Eval} are derived without data contamination. Complete curation procedures, class distributions, and out-of-distribution dataset details are provided in Appendix~\ref{app:datasets}.

\textbf{Architectural Search and Ablations.} 
To identify the optimal configuration for large-scale pre-training, we conducted a systematic empirical search across data augmentations, inductive biases, multi-crop complexity, and model scale using the \texttt{6K-Proxy} dataset, as summarized in Table~\ref{tab:ablations}. Candidate configurations were subsequently validated on the \texttt{26K-Proxy} dataset to select the final architecture and ensure training stability across data scales. This validation revealed that \texttt{READit} achieves representational saturation rapidly, typically by the 8th epoch ($\sim$2.62 GPU-hours). Scaling to the full 2.6M light curves further refines the latent manifold while preserving these early convergence characteristics. Detailed epoch-by-epoch optimization dynamics, including the identification and rejection of high-scoring "shortcut" configurations (B1, B3), are provided in Appendix~\ref{app:ablations}.

\textbf{Architecture and Multi-Crop Configuration.} 
The \texttt{READit} encoder is a 4-layer Transformer with 4 attention heads, a feed-forward dimension of $1024$, and $d_{\text{model}} = 256$. It is coupled with a DINO-style projection head $h(\cdot)$ featuring a $65{,}536$-dimensional output \citep{dino} (reduced to $2048$ for ablation studies). We employ a 9-view multi-crop configuration comprising 3 deterministic GVs ($l = 600$) and 6 LVs ($l \sim \mathcal{U}(100, 200)$) sampled via a hybrid deterministic-stochastic strategy, preserving the strict filter cadence hierarchy ($r > g > i$).

\textbf{Optimization and Scheduling.} 
Pre-training was conducted on the 80\% training split of \texttt{2.6M-Full} ($2.07\text{M}$ sources) for 250 epochs (with an early stopping patience of 20 epochs on validation loss) using 8 NVIDIA A100 GPUs with a global batch size of 800. We utilize the AdamW optimizer with a linear learning rate scaling rule \citep{goyal2017accurate}. To stabilize self-distillation, the learning rate linearly warms up over the first 10 epochs to a peak of $1.56\times 10^{-3}$ (scaled from a base rate of $5\times 10^{-4}$) followed by cosine decay, while teacher temperature $\tau_t$ linearly increases from $0.04$ to a constant $0.07$ over the first 30 epochs. We fix student temperature $\tau_s=0.1$, teacher EMA momentum to $0.996$, and centering momentum to $0.9$. This configuration drives rapid convergence, establishing \texttt{READit} as a sustainable alternative to compute-intensive SSL baselines.

\textbf{Evaluation Protocol.} 
Representational quality is evaluated via \textit{Linear Probing} and \textit{Weighted $k$-NN} \citep{dino} on the frozen encoder representation $\mathbf{z}$. While Linear Probing assesses global linear separability, Weighted $k$-NN evaluates local latent space compactness across both pre-trained and fine-tuned representations (see Appendix~\ref{app:baselines} for classifier configurations). All classification results are reported as the Macro-averaged F1-score, computed as the mean and standard deviation across 100 bootstrap resamples.

\begin{table}[!t] 
\caption{Downstream classification performance (Macro-F1) on the balanced \texttt{120K-Eval} benchmark. Models are evaluated using Linear Probing and Weighted $k$-NN on frozen representations. \textsuperscript{*}For classical hand-crafted features, we report downstream performance using a Random Forest (RF) classifier (Macro-F1: $0.7024\pm0.0015$) instead of the Weighted $k$-NN metric.}
\label{tab:main_results}
\centering
\small
\begin{tabular}{@{}llcc@{}}
\toprule
\textbf{Paradigm} & \textbf{Model} & \textbf{Linear Probe} & \textbf{Weighted $k$-NN} \\
\midrule
Classical Expert        & Hand-Crafted Features\textsuperscript{*} ($r$-band) & $0.5935\pm0.0012$ & -- \\
\midrule
General Time-Series     & Chronos-2 ($r$-band)    & $0.5804\pm0.0022$ & $0.4875\pm0.0025$ \\
Astro Single-Band       & ASTROMER-2 ($r$-band)   & $0.5789\pm0.0016$ & $0.5139\pm0.0019$ \\
\midrule
Astro Multi-Band        & Astra-CLR ($g, r, i$-bands)       & $0.7027\pm0.0011$ & $0.6217\pm0.0030$ \\
\textbf{Proposed}       & \textbf{READit} ($g, r, i$-bands) & $\mathbf{0.7450\pm0.0014}$ & $\mathbf{0.6921\pm0.0020}$ \\
\bottomrule
\end{tabular}
\end{table}

\begin{figure}[!t]
  \centering
  \includegraphics[width=\linewidth]{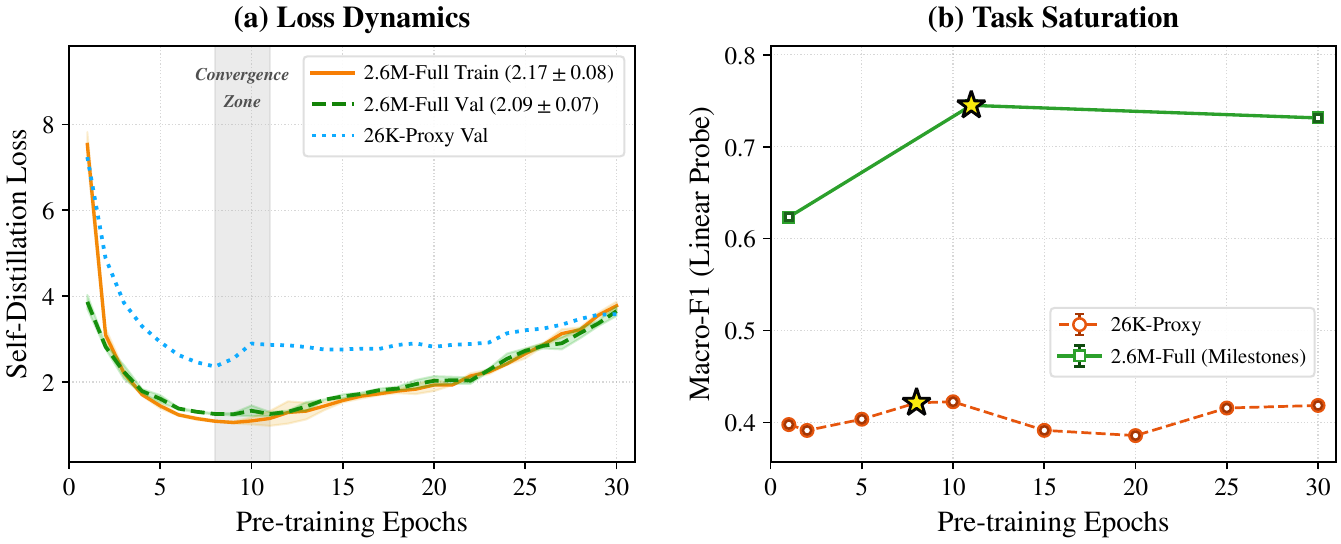}
  \vspace{-2mm}
  \caption{\textbf{Pre-training dynamics and computational efficiency of \texttt{READit}.} 
  \textbf{(a) Loss dynamics:} Self-distillation loss trajectories across pre-training epochs on the \texttt{2.6M-Full} dataset (Train/Val, Mean $\pm$ Std across 3 runs) compared against the \texttt{26K-Proxy} validation loss. The shaded gray band marks the empirical convergence zone (Epochs 8--11). 
  \textbf{(b) Task saturation:} Downstream Macro-F1 scores evaluated via linear probing on the \texttt{120K-Eval} benchmark. Performance saturates rapidly by Epoch~11, matching full pre-training milestones.}
  \label{fig:efficiency_dynamics}
\end{figure}

\subsection{Main Results and Baseline Comparisons}
\label{sec:main_results}
We benchmark \texttt{READit} against domain-specific (Astra-CLR, ASTROMER-2) and general-purpose (Chronos-2) foundation models, alongside classical hand-crafted statistical features \citep{light-curve}. To ensure architecturally faithful comparisons, multi-band models (\texttt{READit}, Astra-CLR) process unified $(g,r,i)$ sequences totaling $l=600$ detections ($D_g=250, D_r=300, D_i=50$). Conversely, univariate SSL baselines and statistical features are evaluated strictly on continuous $r$-band sequences ($D_r=600$) to maximize signal-to-noise, intentionally avoiding uncalibrated post-hoc filter aggregation. Full extraction protocols and baseline implementation details are provided in Appendix~\ref{app:baselines}.

As summarized in Table~\ref{tab:main_results}, \texttt{READit} consistently outperforms all baselines on the \texttt{120K-Eval} benchmark. It achieves a Linear Probing Macro-F1 of $\mathbf{0.7450 \pm 0.0014}$ and a Weighted $k$-NN Macro-F1 of $\mathbf{0.6921 \pm 0.0020}$. The substantial performance margin in the non-parametric $k$-NN metric demonstrates that our self-distillation objective successfully organizes the 12 variability classes into dense, well-separated clusters within the latent manifold, minimizing downstream classification complexity. Furthermore, evaluated on the human-vetted, 7-class \textsc{StarEmbed} ZTF-40K benchmark \citep{li2025}, \texttt{READit} achieves a Linear Probing Macro-F1 of $\mathbf{0.6418 \pm 0.0060}$ and a Weighted $k$-NN Macro-F1 of $\mathbf{0.6262 \pm 0.0077}$ on the strictly non-overlapping test split (see Section~\ref{sec:starembed} for overlap analysis and full splits).

\subsection{Rapid Convergence Analysis and Computational Efficiency}
\label{sec:rapid_convergence}

\begin{figure}[!t]
  \centering
  \includegraphics[width=\linewidth]{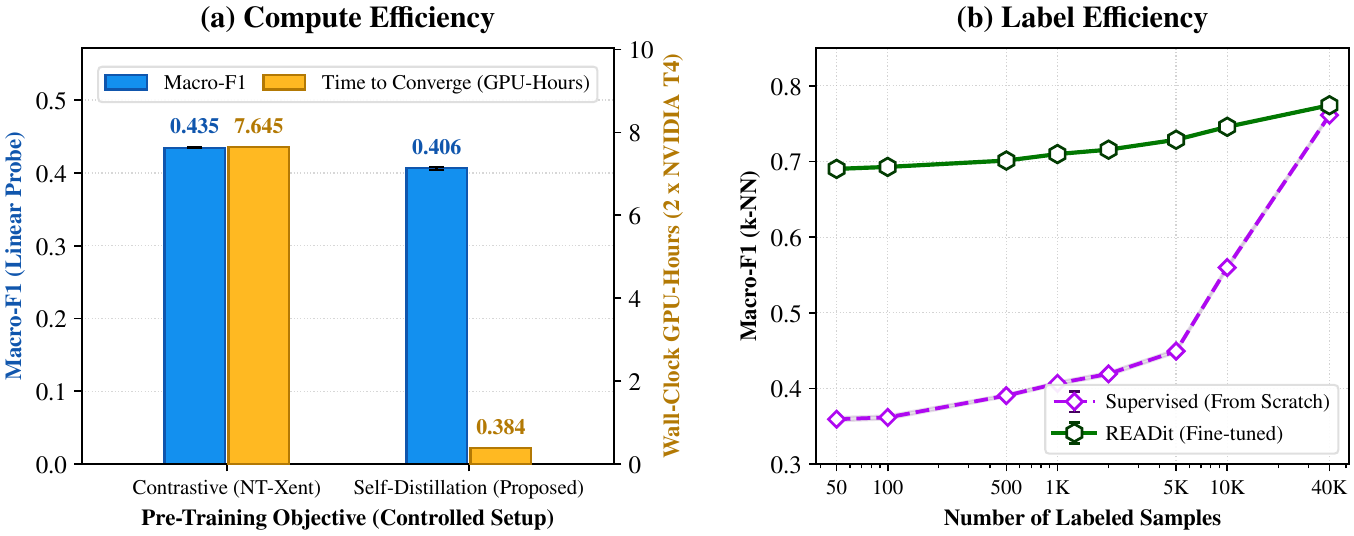}
  \vspace{-2mm}
  \caption{\textbf{Computational and label efficiency.} \textbf{(a) Compute efficiency:} Controlled wall-clock comparison on the \texttt{26K-Proxy} dataset ($2\times$ NVIDIA T4 GPUs; fixed backbone and 2 global views). \texttt{READit} achieves a $19.9\times$ speedup ($95.0\%$ reduction; $0.38$ vs.\ $7.65$ GPU-hours) over contrastive (\texttt{NT-Xent}) baseline. \textbf{(b) Label efficiency:} Downstream Macro-F1 ($k$-NN) on \texttt{120K-Eval}, showing \texttt{READit} exhibits extreme sample efficiency, attaining $\approx 0.69$ Macro-F1 with 50 labels vs.\ $\approx 0.36$ Macro-F1 for supervised training.}
  \label{fig:efficiency_and_label_scaling}
\end{figure}

Figure~\ref{fig:efficiency_dynamics} shows that \texttt{READit} exhibits predictable optimization dynamics, reaching task saturation within $\sim$15 GPU-hours ($\sim$Epoch 11) with near-perfect student--teacher parity ($\Delta < 0.2\%$ Macro-F1). This loss basin is accurately mirrored by the \texttt{26K-Proxy} validation split, whereas training beyond $\sim$ Epoch 11 causes overfitting to stochastic masking noise and observational artifacts.

To isolate the learning objective, Figure~\ref{fig:efficiency_and_label_scaling}(a) benchmarks \texttt{READit} against contrastive (\texttt{NT-Xent}) pre-training under identical hardware ($2\times$ NVIDIA T4), tiny Transformer backbone ($L=4, d=256$), 2 global views with temporal anchoring, and Cosine scheduler on \texttt{26K-Proxy} dataset. While \texttt{NT-Xent} requires $7.65$ GPU-hours ($\sim$ Epoch 123) to reach $0.435$ Macro-F1, \texttt{READit} converges in \textbf{0.38 GPU-hours} ($\sim$ Epoch 4; $0.407$ Macro-F1), delivering an empirical \textbf{19.9$\times$ wall-clock speedup} ($95.0\%$ compute reduction; see Section~\ref{app:controlled_comparison}).

\subsection{Controlled Comparison of Pre-Training Objectives}
\label{app:controlled_comparison}


\begin{table}[!t]
\caption{\textbf{Controlled Comparison of Pre-Training Objectives (\texttt{26K-Proxy}).} Both setups were strictly isolated on identical hardware ($2\times$ NVIDIA T4 GPUs), utilizing the same Tiny Transformer backbone ($L=4, d=256$), 2 deterministic global views (locations: \texttt{start} and \texttt{mid}), and an AdamW optimizer with Cosine Decay (max 150 epochs, patience 15). Downstream Macro-F1 scores are evaluated via Linear Probing on the \texttt{120K-Eval} dataset (bootstrapped mean $\pm$ std).}
\label{tab:controlled_compute}
\centering
\begin{tabular}{@{}lcc@{}}
\toprule
\textbf{Metric} & \textbf{Contrastive (\texttt{NT-Xent})} & \textbf{Self-Distillation (\texttt{READit})} \\
\midrule
Convergence Epoch & 123 & \textbf{4} \\
Mean Time per Epoch (sec) & \textbf{223.77} & 345.92 \\
Total Wall-Clock Time to Converge & 7.65 GPU-hrs (27,523s) & \textbf{0.38 GPU-hrs (1,384s)} \\
Wall-Clock Speedup Factor & 1.0$\times$ & \textbf{19.9$\times$ (95.0\% reduction)} \\
\midrule
Macro-F1 at Equal Compute (0.38 hrs) & 0.3898 $\pm$ 0.0077 & \textbf{0.4065 $\pm$ 0.0022} \\
Macro-F1 at Convergence & \textbf{0.4346 $\pm$ 0.0009} & 0.4065 $\pm$ 0.0022 \\
\bottomrule
\end{tabular}
\end{table}


To isolate the algorithmic impact of the pre-training objective, we conducted a strictly controlled benchmark comparing multi-view contrastive loss (\texttt{NT-Xent}) against self-distillation on the \texttt{26K-Proxy} dataset. Both paradigms were executed on identical hardware ($2\times$ NVIDIA T4 GPUs), sharing the exact same Tiny Transformer backbone ($L=4, d=256$), 2 deterministic global views (\texttt{start} and \texttt{mid}), and an AdamW optimizer with Cosine Decay (max 150 epochs, patience 15). Following their native formulations, the projection-head output dimension was set to $2{,}048$ for self-distillation and $256$ for the contrastive baseline. Downstream Macro-F1 scores were evaluated via Linear Probing on the \texttt{120K-Eval} dataset across 50 bootstrapped iterations.

We synthesize our empirical findings into three core architectural insights:
\begin{enumerate}[leftmargin=*]

\item \textbf{Objective Efficiency (The Controlled 2-View Isolation):} When strictly isolating the learning objective on identical 2-view inputs (Table~\ref{tab:controlled_compute}), self-distillation reaches its loss convergence basin in just $0.38$ GPU-hours ($\sim$Epoch~4), achieving an empirical $\mathbf{19.9\times}$ \textbf{wall-clock speedup} over the contrastive baseline ($7.65$ GPU-hours, Epoch~123). Furthermore, evaluating \textit{time-to-parity}, the contrastive baseline requires $4\text{--}5\times$ more compute ($\sim$1.5 GPU-hours) merely to match the $0.4065$ Macro-F1 that \texttt{READit} attains in $23$ minutes. While prolonged contrastive training eventually plateaus at $0.4346$, it demands an additional $6.15$ GPU-hours of training for a marginal gain of $+0.028$ F1, demonstrating severe diminishing returns per unit of energy.

\item \textbf{Elevating the Representational Ceiling via Temporal Anchoring (9-View Architecture):} While self-distillation converges with extreme rapidity, a 2-view configuration imposes an information bottleneck on representation quality. To overcome this capacity ceiling without compromising convergence velocity, \texttt{READit} pairs 3 global views with multiple multi-scale local crops ($l \sim \mathcal{U}(100, 200)$). As established in Ablation Suite~C (Table~\ref{tab:ablations}), increasing view density directly raises the representational ceiling. Crucially, our comparison between stochastic cropping (as in Astra-CLR) and deterministic anchoring (Configurations A1 vs. B5 in Table~\ref{tab:ablations}) demonstrates that deterministic views spanning the start, middle, and end of the light curve are necessary to guarantee observation of complete morphological lifecycles (e.g., peak outburst and quiescent phases), which random crops frequently omit. As demonstrated on the \texttt{26K-Proxy} dataset (Figure~\ref{fig:ablation_suite_E}), the 9-view \texttt{READit} architecture (A1) elevates downstream performance to $\sim$0.425 Macro-F1 in just $\sim$2.62 GPU-hours ($\sim$Epoch~8; mean epoch duration of $1{,}179.23$ seconds), successfully capturing fine-grained transient morphology while preserving fast convergence.

\item \textbf{Linear Memory Scaling vs. Quadratic Bottlenecks:} Crucially, scaling to a 9-view multi-crop paradigm is computationally and hardware-feasible \textit{only} under self-distillation. Because DINO matches representations across student and teacher heads without negative sampling, its memory footprint scales linearly, $\mathcal{O}(N)$, with respect to the view count. An equivalent 9-view contrastive implementation triggers immediate Out-of-Memory (OOM) failures on standard hardware due to the quadratic, $\mathcal{O}(N^2)$, negative-pair similarity matrix. Thus, \texttt{READit}'s core technical contribution lies in co-designing a linear-memory distillation objective with an anchored multi-crop paradigm, unlocking high representational capacity while preserving sustainable, green-computing runtimes.
\end{enumerate}

\subsection{Label-Efficient Fine-Tuning}
\label{sec:label_efficient}

To evaluate \texttt{READit}'s robustness to label sparsity, we simulate low-data regimes across exponentially scaled subsets ($N \in [50, 40,000]$) of labeled sources for bright objects ($m\le 18$) drawn from the Gaia DR3 variability catalog \citep{GaiaCollaboration_GaiaDR3_2023, Rimoldini_GaiaVariability_2023}. To adapt task-specific decision boundaries without perturbing foundational representations, we unfreeze only the top two Transformer layers for fine-tuning on the $N$ labeled instances; this partial fine-tuning adaptation grants the latent space sufficient flexibility to form compact clusters that fully frozen features cannot achieve. Input sequences ($l=600$) strictly follow the multi-band Global View (GV) hierarchy. 

Following adaptation, we freeze the encoder and evaluate the refined embeddings via Linear Probing and Weighted $k$-NN against a supervised Transformer trained from scratch. As shown in Figure~\ref{fig:efficiency_and_label_scaling}(b), \texttt{READit} dramatically outperforms the supervised baseline in extreme low-data regimes ($N \le 10^3$), where training from scratch fails to generalize. Weighted $k$-NN trajectories indicate that limited supervision primarily refines local latent topology rather than perturbing global representations. At $N = 40,000$ labels, \texttt{READit} reaches a peak Linear Probing Macro-F1 of $0.7873 \pm 0.0011$, consistently surpassing the fully supervised model ($0.7656 \pm 0.0013$). We provide UMAP visualizations comparing the latent representations of the frozen pre-trained and fine-tuned \texttt{READit} encoders on the \texttt{2.6M-Full} dataset in Appendix~\ref{app:umap_indistribution}.

\begin{table}[!t]
    \centering
    \small
    \caption{Zero-shot retrieval and few-shot classification on five held-out out-of-distribution (OOD) ZTF variability classes. The Random Baseline denotes an untrained backbone with identical architecture.}
    \label{tab:zero_few_shot}
    \begin{tabular}{@{}llcc@{}}
        \toprule
        \textbf{Protocol} & \textbf{Metric} & \textbf{Random Baseline} & \textbf{\texttt{READit} (Proposed)} \\
        \midrule
        Zero-Shot Retrieval & Macro-Recall@1 & $46.64\%$ & $\mathbf{90.02\%}$ \\
                            & Macro-Recall@5 & $70.64\%$ & $\mathbf{93.26\%}$ \\
        \midrule
        Few-Shot (Centroid) & 5-Way, 5-Shot (Macro-F1) & $26.72 \pm 4.65\%$ & $\mathbf{73.17 \pm 4.67\%}$ \\
        \bottomrule
    \end{tabular}
\end{table}

\section{Generalization and Transfer}
\label{sec:ood-eval}

\subsection{Zero-Shot and Few-Shot Generalization}
\label{sec:zero-and-few-shot}

To evaluate the representational robustness of \texttt{READit}, we expose it to five completely unseen, out-of-distribution (OOD) astronomical classes. These classes are highly imbalanced, with some categories containing fewer than 15 light curves (see details in Appendix~\ref{app:data_ood_plasticc}).\\
As shown in Table \ref{tab:zero_few_shot}, \texttt{READit} successfully generalizes to these unseen classes in both zero-shot retrieval and 5-way, 5-shot prototypical evaluation. While the randomly initialized baseline achieves a surprisingly high Macro-Recall@5 ($70.64\%$)---a known artifact of raw input-statistic clustering in high-dimensional spaces—it degrades sharply at exact retrieval (Macro-Recall@1) and fails to form coherent decision boundaries in the few-shot regime. In contrast, \texttt{READit} maintains precision across all stringencies, proving its representations are geometrically dense and semantically meaningful. We provide UMAP visualizations of these OOD embeddings in Appendix~\ref{app:umap_ood}.

\subsection{Cross-Survey Transferability}
\label{sec:plasticc-transfer}

\begin{table}[!h]
\caption{Cross-survey transferability to simulated LSST observations (PLAsTiCC) across overlapping optical passbands ($g, r, i$). Frozen representations are evaluated via Zero-Shot Retrieval and 5-Shot Prototypical Classification across 100 randomly sampled episodes. Astronomical classes (see Appendix~\ref{app:data_ood_plasticc}) include Active Galactic Nuclei (AGN), Eclipsing Binaries (ECL), RR Lyrae (RR), and Type~Ia/II Supernovae (SNIa, SNII).}
\label{tab:plasticc_transfer}
\centering
\small
\begin{tabular}{@{}lccc@{}}
\toprule
\textbf{Metric} & \textbf{Random Baseline} & \textbf{Astra-CLR} & \textbf{\texttt{READit} (Proposed)} \\
\midrule
\multicolumn{4}{@{}l}{\textit{Tier 1: Domain Adaptation (3-Way: AGN, ECL, RR)}} \\
\midrule
Zero-Shot Macro-Recall@1 & 54.88\% & 64.06\% & \textbf{75.31\%} \\
Zero-Shot Macro-Recall@5 & 70.60\% & 93.54\% & \textbf{97.61\%} \\
3-Way, 5-Shot (Macro-F1) & $34.89 \pm 4.91\%$ & $53.59 \pm 5.76\%$ & \textbf{60.16 $\pm$ 4.87\%} \\
\midrule
\multicolumn{4}{@{}l}{\textit{Tier 2: Comprehensive Transfer (5-Way: Tier 1 + SNIa, SNII)}} \\
\midrule
Zero-Shot Macro-Recall@1 & 60.84\% & 61.09\% & \textbf{71.72\%} \\
Zero-Shot Macro-Recall@5 & 75.92\% & 88.54\% & \textbf{93.44\%} \\
5-Way, 5-Shot (Macro-F1) & $40.14 \pm 3.51\%$ & $47.14 \pm 3.74\%$ & \textbf{48.73 $\pm$ 4.52\%} \\
\bottomrule
\end{tabular}
\end{table}

As detailed in Table~\ref{tab:plasticc_transfer}, \texttt{READit} demonstrates robust transferability across both evaluation tiers. In Tier~1 (Domain Adaptation), the model effectively overcomes the ZTF-to-PLAsTiCC domain shift, outperforming Astra-CLR by over $6.5\%$ in 5-shot Macro-F1. In Tier~2, we introduce completely unseen explosive transients (SNIa, SNII) to evaluate novel task discovery. While the zero-shot latent topology remains highly structured (achieving 93.44\% Recall@5), the 5-shot Macro-F1 highlights the inherent difficulty of fine-grained photometric supernova classification. Differentiating between physically similar transient subtypes (e.g., SNIa vs.\ SNII) using only 5 support samples presents a challenging decision boundary problem. Despite this severe data scarcity, \texttt{READit} strictly outperforms both the random baseline and the pre-trained Astra-CLR framework (48.73\% vs.\ 47.14\%), confirming that the self-distilled representations capture transferable morphological features even under severe domain shift.

\section{StarEmbed Benchmarking and Source Overlap Analysis}
\label{sec:starembed}

\begin{table}[t]
\caption{\textbf{StarEmbed (ZTF-40K) Class Distribution and Partition Counts.} Summary of the seven variable star classes across the training split, the full official test set (\texttt{Test [Full]}), and the strictly non-overlapping evaluation subset (\texttt{Test [Filtered]}). Totals per class reflect unique cataloged objects across the primary train and full test splits\citep{li2025}.}
\label{tab:starembed_counts}
\centering
\small
\begin{tabular}{@{}llrrrr@{}}
\toprule
\textbf{Class ID} & \textbf{Variability Type} & \textbf{Train} & \textbf{Test [Full]} & \textbf{Test [Filtered]} & \textbf{Class Total} \\
\midrule
\texttt{EW}      & Contact Eclipsing Binary           & 18,997 & 5,386 & 2,248 & 24,383 \\
\texttt{EA}      & Algol-type Eclipsing Binary        & 2,889  & 817   & 375   & 3,706  \\
\texttt{RRab}    & Fundamental-Mode RR~Lyrae          & 1,386  & 397   & 215   & 1,783  \\
\texttt{RRc}     & First-Overtone RR~Lyrae            & 3,233  & 926   & 422   & 4,159  \\
\texttt{RRd}     & Double-Mode RR~Lyrae               & 298    & 83    & 45    & 381    \\
\texttt{RS CVn}  & RS~Canum Venaticorum Active Binary & 941    & 276   & 141   & 1,217  \\
\texttt{LPV}     & Long-Period Variable               & 255    & 70    & 41    & 325    \\
\midrule
\textbf{Total}   &                                    & \textbf{27,999} & \textbf{7,955} & \textbf{3,487} & \textbf{35,954} \\
\bottomrule
\end{tabular}
\end{table}


\begin{table}[h]
\centering
\caption{\textbf{StarEmbed (ZTF-40K) Downstream Benchmark Performance.} Evaluated using frozen representations extracted from the pre-trained \texttt{READit} Teacher network across Linear Probing and Weighted $k$-NN. Metrics are computed over 100 bootstrapped iterations and reported as $\text{Mean} \pm \text{Std}$.}
\label{tab:starembed_metrics}
\setlength{\tabcolsep}{6pt}
\resizebox{\linewidth}{!}{%
\begin{tabular}{@{}llcccc@{}}
\toprule
\textbf{Evaluation Split} & \textbf{Classifier} & \textbf{Accuracy} & \textbf{Macro-Precision} & \textbf{Macro-Recall} & \textbf{Macro-F1} \\
\midrule
\multirow{2}{*}{\textbf{Test [Full]}} 
 & Linear Probe     & 0.8020 $\pm$ 0.0028 & 0.6169 $\pm$ 0.0048 & 0.7522 $\pm$ 0.0052 & \textbf{0.6581 $\pm$ 0.0046} \\
 & Weighted $k$-NN  & 0.8674 $\pm$ 0.0016 & 0.7548 $\pm$ 0.0176 & 0.6127 $\pm$ 0.0077 & 0.6434 $\pm$ 0.0079 \\
\midrule
\multirow{2}{*}{\textbf{Test [Filtered]}} 
 & Linear Probe     & 0.7601 $\pm$ 0.0039 & 0.5997 $\pm$ 0.0063 & 0.7430 $\pm$ 0.0061 & \textbf{0.6418 $\pm$ 0.0060} \\
 & Weighted $k$-NN  & 0.8428 $\pm$ 0.0020 & 0.7323 $\pm$ 0.0340 & 0.6069 $\pm$ 0.0070 & 0.6262 $\pm$ 0.0077 \\
\bottomrule
\end{tabular}%
}
\end{table}



To evaluate the representational quality of \texttt{READit} on expert-vetted labels, we benchmark on the ZTF-40K periodic variable star dataset from \textsc{StarEmbed} \citep{li2025}. Ground-truth classifications adhere to the Catalina Surveys Periodic Variable Star Catalog \citep[CSDR1;][]{drake2014catalina} taxonomy, retaining seven in-distribution periodic variable classes: contact eclipsing binaries (\texttt{EW}), detached/semi-detached Algol-type eclipsing binaries (\texttt{EA}), fundamental-mode RR~Lyrae (\texttt{RRab}), first-overtone RR~Lyrae (\texttt{RRc}), double-mode RR~Lyrae (\texttt{RRd}), RS~Canum Venaticorum-type active binaries (\texttt{RS CVn}), and Long-Period Variables (\texttt{LPV}).

Equatorial coordinates ($\alpha, \delta$) are extracted directly from the Catalina identifiers (\texttt{csdr1\_id}) via standard IAU sexagesimal coordinate parsing. To maintain consistent spatial indexing with our pre-training catalog, each source is mapped to a unique 64-bit integer corresponding to its Order~29 nested HEALPix index ($N_{\mathrm{side}} = 2^{29}$, yielding a sub-milliarcsecond pixel scale of $\approx 0.4\text{ mas}$).

Because \texttt{READit} was pre-trained on an unlabeled data of $2{,}594{,}260$ ZTF light curves, identifying and isolating spatial overlap is critical to rule out data contamination. We construct a 3D spherical $k$-d tree over the Cartesian coordinates of all pre-training sources and query the angular separation ($\Delta\theta$) of each StarEmbed test source to its nearest pre-training neighbor. Objects within an angular separation of $\Delta\theta < 1.5''$ are identified as potentially observed during pre-training. Consequently, we define two distinct evaluation splits: (i)~\texttt{Test [Full]}, comprising the entire official benchmark test set meeting the quality criteria, and (ii)~\texttt{Test [Filtered]}, consisting strictly of genuinely unseen, spatially isolated sources ($\Delta\theta \ge 1.5''$) to benchmark out-of-sample generalization without prior exposure (Table~\ref{tab:starembed_counts}).

Prior to feature extraction, we require that each candidate light curve contains at least 10 valid photometric detections in both the ZTF $g$ and $r$ passbands ($D_g \ge 10$ and $D_r \ge 10$). All input preprocessing steps strictly mirror the pipeline detailed in Section~\ref{sub:data_aug} and Section~\ref{app:data_ood_plasticc}.

\begin{table}[!ht] 
\caption{Downstream classification performance (Macro-F1) on the \textbf{StarEmbed (ZTF-40K) Test [Filtered] dataset}. Models are evaluated using Linear Probing and Weighted $k$-NN on frozen representations. \textsuperscript{*}For classical hand-crafted features, we report downstream performance using a Random Forest (RF) classifier (Macro-F1: $0.6429\pm0.0089$) instead of the Weighted $k$-NN metric.}
\label{tab:main_results_star}
\centering
\small
\begin{tabular}{@{}llcc@{}}
\toprule
\textbf{Paradigm} & \textbf{Model} & \textbf{Linear Probe} & \textbf{Weighted $k$-NN} \\
\midrule
Classical Expert        & Hand-Crafted Features\textsuperscript{*} ($r$-band) & $0.5550\pm0.0078$ & -- \\
\midrule
General Time-Series     & Chronos-2 ($r$-band)    & $0.6347\pm0.0095$ & $0.5896\pm0.0072$ \\
Astro Single-Band       & ASTROMER-2 ($r$-band)   & $0.5776\pm0.0090$ & $0.5732\pm0.0095$ \\
\midrule
Astro Multi-Band        & Astra-CLR ($g, r, i$-bands)       & $0.5775 \pm 0.0052$ & $0.5656 \pm 0.0073$ \\
\textbf{Proposed}       & \textbf{READit} ($g, r, i$-bands) & $\mathbf{0.6418 \pm 0.0060}$ & $\mathbf{0.6262 \pm 0.0077}$ \\
\bottomrule
\end{tabular}
\end{table}

\begin{figure}[!h]
  \centering
  \includegraphics[width=\linewidth]{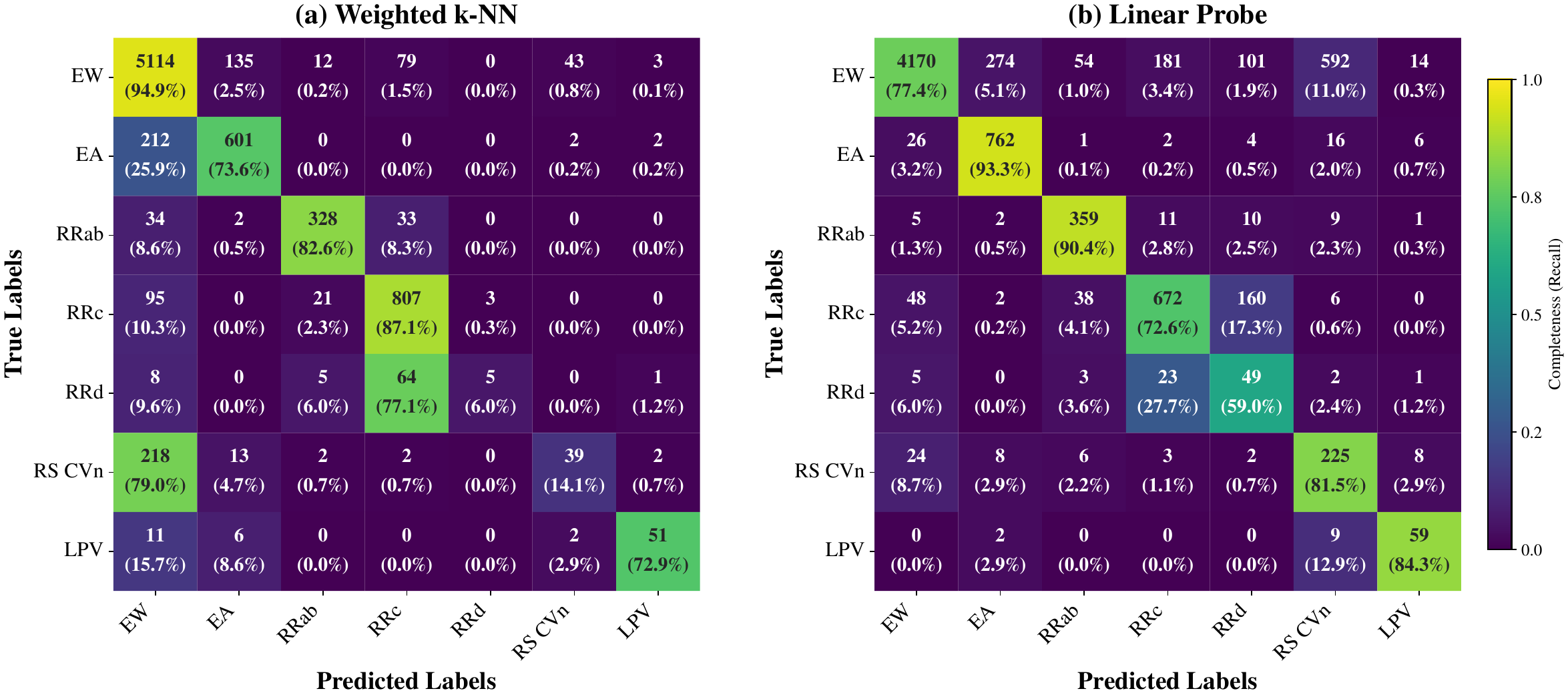}
  \vspace{-2mm}
  \caption{Confusion matrices of \texttt{READit} representations evaluated via Weighted $k$-NN and Linear Probing on the \textbf{StarEmbed (ZTF-40K) Test [Full]} dataset.}
  \label{fig:cm-star-test-full}
\end{figure}


\begin{figure}[!hb]
  \centering
  \includegraphics[width=\linewidth]{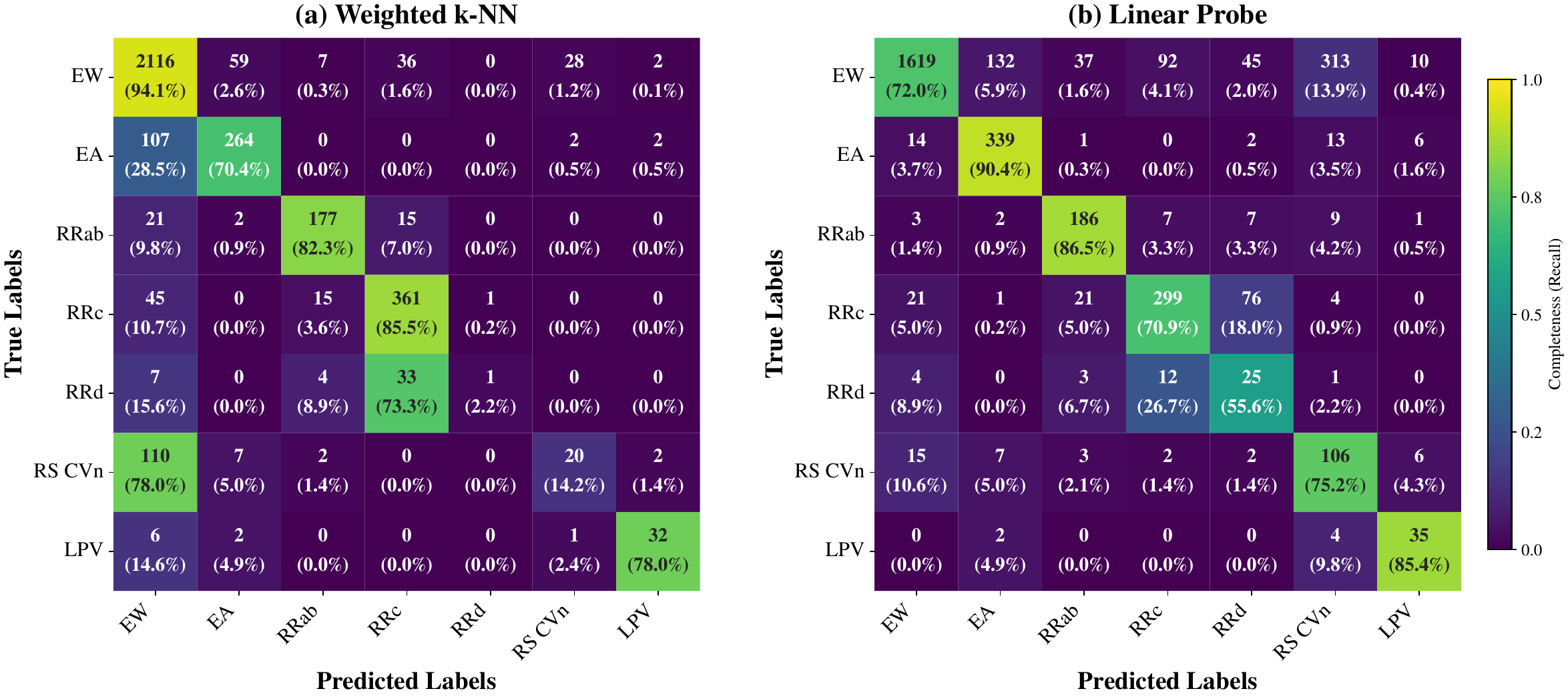}
  \vspace{-2mm}
  \caption{Confusion matrices of \texttt{READit} representations evaluated via Weighted $k$-NN and Linear Probing on the \textbf{StarEmbed (ZTF-40K) Test [Filtered]} dataset.}
  \label{fig:cm-star-test-filtered}
\end{figure}


We evaluate frozen representations extracted from the pre-trained \texttt{READit} Teacher network using both Linear Probing and Weighted $k$-NN. As reported in Table~\ref{tab:starembed_metrics}, all metrics are computed over 100 bootstrapped iterations and presented as $\text{Mean} \pm \text{Std}$. The negligible performance delta between the full test catalog (Macro-F1: $0.6581$) and the strictly non-overlapping subset (Macro-F1: $0.6418$) conclusively confirms out-of-sample generalization without memorization. Furthermore, we provide the full confusion matrices (measuring class-wise completeness and recall) for both \texttt{Test [Full]} and \texttt{Test [Filtered]} in Figures~\ref{fig:cm-star-test-full} and~\ref{fig:cm-star-test-filtered}, with baseline model comparisons on this catalog summarized in Table~\ref{tab:main_results_star}.
We also perform hyperparameter sensitivity analyses on StarEmbed (\texttt{Test [Filtered]}) across $C \in \{0.1, 1.0, 10.0\}$ for Linear Probing and $k \in \{5, 10, 20, 50\}$ for Weighted $k$-NN:
\begin{enumerate}[leftmargin=*]
\item \textbf{Linear Probing ($C$):} Downstream Macro-F1 remains stable across orders of magnitude: $C=0.1$ ($0.6435 \pm 0.0074$), $C=1.0$ ($0.6418 \pm 0.0060$), $C=10.0$ ($0.6294 \pm 0.0030$).
\item \textbf{Weighted $k$-NN ($k$):} Macro-F1 remains consistent across neighborhood sizes: $k=5$ ($0.6331 \pm 0.0067$), $k=10$ ($0.6415 \pm 0.0104$), $k=20$ ($0.6262 \pm 0.0077$), $k=50$ ($0.6079 \pm 0.0087$).
\end{enumerate}
Overall, classification performance remains robust across hyperparameter variations, peaking marginally at $C=0.1$ ($0.6435$) and $k=10$ ($0.6415$), confirming that our empirical findings are not sensitive to downstream tuning choices..

\section{Discussion and Limitations}
\label{sec:discussion}

\paragraph{Computational Sustainability and Optimization Stability.} 
The transition to petabyte-scale time-domain surveys necessitates architectures that balance computational sustainability with sample efficiency and competitive representation quality. \texttt{READit} achieves optimal representational convergence on $\sim 2.1$ million light curves in just 11 epochs ($\approx 15$ GPU-hours), delivering a controlled $19.9\times$ wall-clock speedup ($95.0\%$ compute reduction) over contrastive objectives via linear $\mathcal{O}(N)$ memory scaling (Appendix~\ref{app:controlled_comparison}) and aligning with ``Green AI'' principles. Crucially, our proxy analyses reveal that while numerical shortcut configurations (integer positional encodings or linear filter projections; Appendix~\ref{app:ablations}) inflate short-term proxy scores by memorizing cadence artifacts, their validation loss diverges from downstream feature quality. By enforcing physically grounded priors (continuous MJD encoding and non-linear wavelength projections), \texttt{READit} maintains strict alignment between optimization convergence and peak representation quality, enabling reliable unguided self-supervised deployment without labeled early-stopping triggers.

\paragraph{Limitations and Future Work.} 
First, while numerical shortcut configurations yield higher short-term proxy F1-scores (Appendix~\ref{app:ablations}) alongside practical hardware advantages---integer indices avoid 32-bit floating-point MJD overhead to facilitate mixed-precision training, while linear filter projections reduce parameter counts---they exhibit loss divergence and weaker cross-survey transfer. Investigating the underlying mechanisms of this shortcut learning to safely harness its memory efficiency remains an open avenue. Second, while \texttt{READit} achieves strong zero-shot clustering, resolving fine-grained boundaries between physically similar transient subtypes (e.g., SNIa vs.\ SNII) under extreme few-shot constraints remains challenging. Finally, while transfer to simulated LSST observations (PLAsTiCC) succeeds across optical bands, extending \texttt{READit} to non-optical regimes (e.g., X-ray or radio) and heterogeneous real-world archives (e.g., OGLE) will require survey-specific calibration for differing noise floors and cadences.

\section{Conclusion}
\label{sec:conclusion}

In this work, we introduced \texttt{READit}, a compute-efficient self-supervised foundation model for irregular, multi-band photometric time-series. By coupling a compact Transformer featuring continuous temporal and wavelength encodings with an anchored multi-crop self-distillation objective, \texttt{READit} effectively models irregularly sampled photometric data. Pre-trained on $\sim 2.1$ million ZTF light curves, \texttt{READit} converges in just 11 epochs ($\approx 15$ GPU-hours)---delivering a controlled $19.9\times$ wall-clock speedup ($95.0\%$ compute reduction) over contrastive objectives---while outperforming foundation baselines and classical features on \texttt{120K-Eval} and achieving reliable zero-leakage performance on the human-vetted \textsc{StarEmbed} benchmark. Furthermore, the learned representations exhibit strong label efficiency under extreme data scarcity and transfer robustly to simulated LSST observations (PLAsTiCC) across unseen transients. By demonstrating that domain-aware physical priors can dramatically accelerate optimization without sacrificing representational quality, \texttt{READit} establishes a sustainable foundation model for scientific discovery in the petabyte-scale era of the Vera C. Rubin Observatory.

\section{Software and Model Availability}
\label{sec:software}

To facilitate reproducibility, transparency, and community adoption, all resources developed in this work are made openly available:
\begin{itemize}[leftmargin=*]
    \item \textbf{Source Code:} The complete codebase for data curation, self-distillation pre-training, ablation suites, and downstream evaluation pipelines is available on GitHub under the \texttt{ASTRA} framework repository at \url{https://github.com/TorshaMajumder/astra}.
    \item \textbf{Model Weights:} Pre-trained checkpoints for \texttt{READit} and optimized ONNX runtime weights, are archived on the Hugging Face Hub\footnote{\url{https://huggingface.co/ashrot/READit}}.
\end{itemize}

\section*{Acknowledgments}

The author expresses sincere gratitude to Maria Pruzhinskaya, Konstantin Malanchev, and Emille E. O. Ishida for valuable discussions and feedback during earlier conceptual stages of this research.
This research was conducted as part of the broader \texttt{ASTRA} framework (encompassing \textsc{Astra-CLR} and \texttt{READit}), which received primary computational support through the NVIDIA Academic Grant Program. Specifically, core framework development, distributed multi-GPU pre-training, and large-scale optimization were performed on an NVIDIA Brev cloud instance with eight NVIDIA A100 (80\,GB) Tensor Core GPUs and supported by the NVIDIA CUDA acceleration toolkit.

The author also gratefully acknowledges computational resources provided by Kaggle, which enabled the extensive hyperparameter ablation suites, controlled hardware-isolated baseline benchmarks, and downstream evaluation pipelines on NVIDIA T4 GPUs.

\paragraph{AI Use Statement.}
During the preparation of this manuscript, the author utilized generative AI tools (Google Gemini) exclusively for assisting with \LaTeX{} formatting, proofreading, and refining academic phrasing to enhance readability and clarity. The author independently conceived the research questions and methodological architecture, developed the software pipelines, executed all empirical experiments, performed all statistical analyses, and thoroughly vetted all text, tables, and figures. The author assumes full and sole responsibility for the scientific integrity, originality, and final content presented in this work.

\bibliographystyle{apsrev4-1}

\bibliography{oja_template}

\clearpage
\begin{appendix}

\section{Dataset Details, Curation, and Class Distributions}
\label{app:datasets}

All datasets in this study are derived from the cross-matched \texttt{Zubercal} $\times$ \texttt{Gaia} catalog curated and publicly released alongside the Astra-CLR framework \citep{astraclr}. Importantly, we note that the astronomical variability labels in this catalog are derived from automated machine-learning classification pipelines (specifically, the Gaia DR3 variability processing pipeline; \citealt{Rimoldini_GaiaVariability_2023, eyer2023gaiadr3}) rather than human annotation or exhaustive spectroscopic confirmation. Following established self-supervised learning benchmarks in time-domain astronomy \citep{astraclr}, these machine-generated annotations serve as a standardized, survey-scale proxy ground truth for downstream evaluation.

\begin{figure}[!h]
  \centering
  \includegraphics[width=0.88\linewidth]{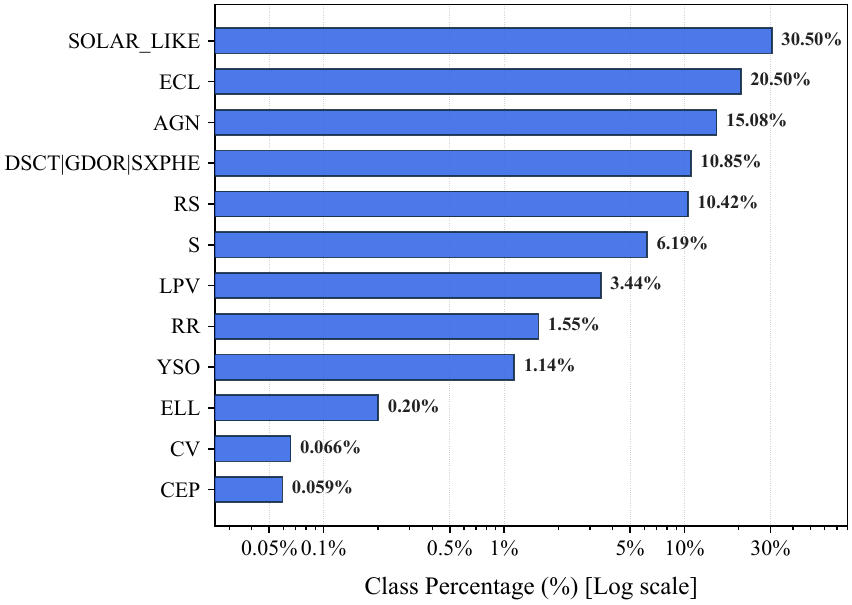}
  \vspace{-2mm}
  \caption{\textbf{Class distribution across in-distribution variability types.} Relative class frequencies across all 12 astrophysical variability categories shared identically between the \texttt{2.6M-Full} catalog and the \texttt{26K-Proxy} validation subset. The logarithmic vertical axis illustrates the severe class imbalance inherent to astronomical surveys, spanning over three orders of magnitude from majority Solar-like variables (\texttt{SOLAR\_LIKE}, $30.50\%$) to rare classes such as Classical Cepheids (\texttt{CEP}, $0.059\%$) and Cataclysmic Variables (\texttt{CV}, $0.066\%$).}
  \label{fig:class_distribution}
\end{figure}

\subsection{In-Distribution Datasets: Pre-training and Evaluation Benchmarks}
\label{app:data_indistribution}

Our primary in-distribution dataset comprises $2{,}593{,}567$ multi-band light curves across 12 broad astronomical variability classes, designated as \texttt{2.6M-Full}. We partition \texttt{2.6M-Full} into a strict 80/20 split: the 80\% training partition ($2{,}073,458$ light curves) is used exclusively for self-supervised pre-training, while the isolated 20\% validation pool ($\approx 520\text{K}$ light curves) serves as the reservoir from which the \texttt{6K-Proxy} and \texttt{120K-Eval} evaluation benchmarks are derived, guaranteeing zero data leakage between pre-training and downstream testing.

From this isolated validation pool, we extract three distinct experimental subsets:
\begin{enumerate}[leftmargin=*]
    \item \textbf{\texttt{6K-Proxy} (Ablation Benchmark):} A class-balanced subset containing 500 light curves per class across all 12 types ($6,000$ sources total). This dataset is partitioned into an $80/20$ train-validation split and is utilized for rapid convergence benchmarking and the extensive architectural ablation search detailed in Table~\ref{tab:ablations}.
    \item \textbf{\texttt{26K-Proxy} (Scaling \& Optimization Benchmark):} An imbalanced subset of $26{,}250$ light curves derived strictly from the 80\% pre-training partition. By replicating the natural, highly skewed class frequencies of the full survey, this dataset is utilized to validate optimization stability, test controlled objective speedups, and ensure our architectural findings hold robustly across data scales.
    \item \textbf{\texttt{120K-Eval} (Downstream Evaluation Benchmark):} A standardized, class-balanced benchmark comprising $10,000$ training light curves per class ($120,000$ samples total) and $2,000$ validation light curves per class ($24,000$ samples total). Because the isolated $\sim$520K validation pool contains fewer than $12,000$ unique sources for five minority classes (\texttt{CV}, \texttt{ELL}, \texttt{RR}, \texttt{CEP}, and \texttt{YSO}), we enforce a strict source-disjoint oversampling protocol to guarantee zero data leakage. Specifically, all available unique sources for these five classes are first extracted and partitioned via an 80/20 split into completely disjoint training and validation pools. Each pool is then oversampled \textit{independently} to reach the target $10,000$ training and $2,000$ validation samples. For example, the $340$ unique \texttt{CV} sources in the isolated pool are first partitioned into $272$ training and $68$ validation sources prior to independent oversampling. This dataset is utilized for linear probing, weighted $k$-NN evaluations, baseline comparisons (Section~\ref{sec:main_results}), and label-efficiency experiments (Section~\ref{sec:label_efficient}).
\end{enumerate}

Figure~\ref{fig:class_distribution} illustrates the overall class distribution of the uncurated \texttt{2.6M-Full} catalog, highlighting the severe class imbalance that is preserved within the \texttt{26K-Proxy} subset.

\subsection{Out-of-Distribution and Cross-Survey Datasets (OOD and PLAsTiCC)}
\label{app:data_ood_plasticc}

\paragraph{ZTF Out-of-Distribution Benchmark (\texttt{OOD-Eval}).}
To assess zero-shot retrieval and few-shot adaptation on unseen physical phenomena, we construct an out-of-distribution evaluation set from the ZTF DR16 catalog comprising five classes excluded from all pre-training stages: $\beta$ Cephei stars (\texttt{BCEP}), Microlensing events (\texttt{MICROLENSING}), R Coronae Borealis stars (\texttt{RCB}), Supernovae (\texttt{SN}), and Variable White Dwarfs (\texttt{WD}). The data curation and standardization pipeline follows the identical protocol established for the pre-training dataset (Section~\ref{sub:data_aug}). Detailed class counts are summarized in Table~\ref{tab:ood_plasticc_datasets}.

\begin{table}[!t]
\centering
\small
\caption{\textbf{Summary of Out-of-Distribution (\texttt{OOD-Eval}) and Cross-Survey (\texttt{PLAsTiCC}) evaluation datasets.} Sample counts reflect the final light curves retained after preprocessing. Classes with $<10$ samples in PLAsTiCC are excluded from few-shot classification.}
\label{tab:ood_plasticc_datasets}
\vspace{1mm}
\setlength{\tabcolsep}{6pt}
\begin{tabular}{lllr}
\toprule
\textbf{Dataset} & \textbf{Variability / Transient Category} & \textbf{Class Identifier} & \textbf{Sample Count} \\
\midrule
\multirow{5}{*}{\texttt{OOD-Eval}} 
  & $\beta$ Cephei Stars        & \texttt{BCEP}         & 25  \\
  & Microlensing Events         & \texttt{MICROLENSING} & 13  \\
  & R Coronae Borealis Stars    & \texttt{RCB}          & 13  \\
  & Supernovae                  & \texttt{SN}           & 136 \\
  & Variable White Dwarfs       & \texttt{WD}           & 248 \\
  \cmidrule(lr){2-4}
  & \textit{Subtotal}           &                       & \textbf{435} \\
\midrule
\multirow{7}{*}{\texttt{PLAsTiCC}} 
  & Active Galactic Nuclei      & \texttt{AGN}          & 82  \\
  & Eclipsing Binary Stars      & \texttt{ECL}          & 92  \\
  & RR Lyrae Stars              & \texttt{RR}           & 57  \\
  & Type II Supernovae          & \texttt{SNII}         & 93  \\
  & Type Ia Supernovae          & \texttt{SNIa}         & 263 \\
  & Microlensing Events         & \texttt{MICROLENSING} & 5   \\
  & Tidal Disruption Events     & \texttt{TDE}          & 6   \\
  \cmidrule(lr){2-4}
  & \textit{Subtotal}           &                       & \textbf{598} \\
\bottomrule
\end{tabular}
\end{table}

\paragraph{Cross-Survey Transfer Benchmark (\texttt{PLAsTiCC}).}
To evaluate zero-shot and few-shot cross-instrument generalizability, we extract simulated light curves from the Photometric LSST Astronomical Time-Series Classification Challenge \citep[PLAsTiCC;][]{plasticc_dataset, kessler2019models}. To ensure high signal-to-noise and dense temporal sampling, we restrict our sample to objects located within the Deep Drilling Fields (\texttt{ddf = 1}). Integer class identifiers are mapped to physical astrophysical classifications in accordance with \citet{kessler2019models} and \citet{hlozek2023results}. 

From this catalog, we construct two evaluation subsets:
\begin{enumerate*}[label=(\roman*)]
    \item a \textit{Domain Adaptation} subset containing known physical classes present in ZTF pre-training (Active Galactic Nuclei [\texttt{AGN}], RR Lyrae stars [\texttt{RR}], and Eclipsing Binaries [\texttt{ECL}]); and
    \item a \textit{Comprehensive Transfer} subset introducing explosive transients unseen during pre-training (Type~Ia Supernovae [\texttt{SNIa}] and Type~II Supernovae [\texttt{SNII}]).
\end{enumerate*}

To align with \texttt{READit}'s multi-band architecture, we retain observations strictly in the $g$, $r$, and $i$ passbands. Measurements are filtered to retain high-significance detections ($\text{SNR} > 3$). Raw fluxes and flux uncertainties are converted to apparent AB magnitudes using the PLAsTiCC zero-point $m_0 = 27.5\,\text{mag}$ via standard error propagation:
\begin{equation}
    m = -2.5 \log_{10}(f) + 27.5, \quad \sigma_m = \frac{2.5}{\ln(10)} \frac{\sigma_f}{f}.
\end{equation}
To ensure sufficient temporal support while accommodating finite transient lifespans, we enforce a minimum threshold of 10 detections in both the $g$ and $r$ bands, leaving the sparser $i$ band unconstrained. Light curves are subsequently processed via the standardization and random-window pipeline described in Section~\ref{sub:data_aug}. Under these strict quality criteria, no kilonova candidates met the observational threshold, and they were consequently omitted. The final sample breakdown across all transfer classes is presented in Table~\ref{tab:ood_plasticc_datasets}.

\section{Self-Supervised Distillation Objective Formulation}
\label{app:dino_formulation}

Following the DINO self-distillation paradigm \citep{dino}, the \texttt{READit} framework utilizes an asymmetric teacher--student architecture. Both the student network $g_{\theta_s}$ and teacher network $g_{\theta_t}$ share identical Transformer-encoder backbones and non-linear multi-layer perceptron (MLP) projection heads $h(\cdot)$, but maintain separate parameter sets $\theta_s$ and $\theta_t$. 

\paragraph{Parameter Updates via Exponential Moving Average (EMA).}
While the student parameters $\theta_s$ are optimized via stochastic gradient descent by minimizing the cross-entropy loss, the teacher parameters $\theta_t$ are updated via an Exponential Moving Average (EMA) of the student weights:
\begin{equation}
    \theta_t \leftarrow \lambda \theta_t + (1 - \lambda) \theta_s,
\label{eq:ema_update}
\end{equation}
where $\lambda \in [0, 1)$ is the momentum coefficient following a cosine schedule from $0.996$ toward $1.0$ during training.

\paragraph{Cross-View Distillation and Sharpening.}
Given an astronomical source, the input pipeline constructs a set of multi-scale views $\mathcal{V}$ consisting of Global Views (GVs, $x_g$) and Local Views (LVs, $x_l$). For any view $x$, the backbone extracts a global pooled vector $\mathbf{z}$, which is mapped by the projection head to a $K$-dimensional latent space, yielding the logit vector $g(x) = h(\mathbf{z}) \in \mathbb{R}^K$.

The networks output probability distributions $P_s$ and $P_t$ over $K$ dimensions via temperature-scaled softmax functions:
\begin{equation}
    P_s(x)^{(k)} = \frac{\exp\left(g_{\theta_s}(x)^{(k)} / \tau_s\right)}{\sum_{j=1}^K \exp\left(g_{\theta_s}(x)^{(j)} / \tau_s\right)}, \quad 
    P_t(x)^{(k)} = \frac{\exp\left((g_{\theta_t}(x)^{(k)} - c^{(k)}) / \tau_t\right)}{\sum_{j=1}^K \exp\left((g_{\theta_t}(x)^{(j)} - c^{(j)}) / \tau_t\right)},
\label{eq:softmax_distributions}
\end{equation}
where $\tau_s = 0.1$ denotes the fixed student temperature, and $\tau_t$ is the dynamic teacher temperature. Following standard distillation protocols, $\tau_t$ undergoes a linear warmup over the first $E_{\text{warmup}} = 30$ epochs from $\tau_{\text{start}} = 0.04$ to $\tau_{\text{base}} = 0.07$, after which it remains constant:
\begin{equation}
    \tau_t(e) = 
    \begin{cases} 
        \tau_{\text{start}} + (\tau_{\text{base}} - \tau_{\text{start}}) \cdot \left(\frac{e}{E_{\text{warmup}}}\right), & \text{if } e < E_{\text{warmup}}, \\ 
        \tau_{\text{base}}, & \text{if } e \ge E_{\text{warmup}},
    \end{cases}
\label{eq:teacher_temp_schedule}
\end{equation}
where $e$ denotes the pre-training epoch. As established in Section~\ref{sec:rapid_convergence}, \texttt{READit} achieves peak representational saturation early, within 15 GPU-hours, at $\sim$ Epoch $11$ (at which point $\tau_t \approx 0.051$), enabling early stopping before completing the planned 30-epoch warmup. Setting the teacher temperature lower than the student temperature ($\tau_t < \tau_s$) induces \textbf{sharpening}, which prevents the probability distribution from collapsing into a uniform distribution across all $K$ dimensions.

\paragraph{Centering Dynamics (Preventing Collapse).}
To prevent representation collapse (where all samples map to an identical dimension regardless of input), teacher logits are centered by subtracting a running bias vector $\mathbf{c} \in \mathbb{R}^K$. The center vector $\mathbf{c}$ is updated across minibatch iterations of size $B$ using momentum coefficient $m > 0$:
\begin{equation}
    \mathbf{c} \leftarrow m \mathbf{c} + (1 - m) \frac{1}{B} \sum_{i=1}^B g_{\theta_t}(x_i),
\label{eq:centering_update}
\end{equation}
where $m = 0.9$. Centering ensures that the teacher's probability distribution does not dominate in any single dimension, while sharpening prevents it from collapsing to a uniform distribution.

\paragraph{Objective Function.}
The student is trained to predict the teacher's output distribution across asymmetric views. Specifically, the teacher receives only Global Views ($x_g$), while the student processes both Global and Local Views ($x' \in \mathcal{V} \setminus \{x_g\}$). The self-distillation objective minimizes the cross-entropy loss $H(P_t, P_s)$:
\begin{equation}
    \min_{\theta_s} \sum_{x_g \in \mathcal{V}_{\text{global}}} \sum_{x' \in \mathcal{V} \setminus \{x_g\}} H(P_t(x_g), P_s(x')), \quad \text{where } H(P_t, P_s) = - \sum_{k=1}^K P_t^{(k)} \log P_s^{(k)}.
\end{equation}
Gradients are propagated exclusively through the student parameters $\theta_s$, while the teacher weights are updated strictly via the EMA dynamics in Eq.~\eqref{eq:ema_update}.

\section{Baseline Details and Downstream Classifier Configurations}
\label{app:baselines}

\paragraph{Classical Hand-Crafted Feature Baseline.}
To benchmark \texttt{READit} against domain-expert feature engineering, we extract statistical and morphological features using the open-source \texttt{light-curve} package \citep{light-curve}. As outlined in Section~\ref{sec:main_results}, features are extracted exclusively from the ZTF $r$-band to maximize temporal cadence and signal-to-noise ratio. In total, 42 scalar features are computed per light curve across four core physical dimensions and standardized to zero-mean and unit-variance:
\begin{itemize}[leftmargin=*]
    \item \textbf{Statistical Moments \& Distributional Metrics:} Mean, WeightedMean, Median, StandardDeviation, Skew, Kurtosis, MedianAbsoluteDeviation, InterPercentileRange, AndersonDarlingNormal, ReducedChi2, and MeanVariance.
    \item \textbf{Variability \& Morphological Indices:} Amplitude, PercentAmplitude, ExcessVariance, Cusum, $\eta$, $\eta_e$, StetsonK, Roms, OtsuSplit, Beyond1Std, MagnitudePercentageRatio, MedianBufferRangePercentage, and PercentDifferenceMagnitudePercentile.
    \item \textbf{Temporal Sampling \& Trend Properties:} ObservationCount, Duration, TimeMean, TimeStandardDeviation, MinimumTimeInterval, MaximumTimeInterval, MaximumSlope, LinearTrend, and LinearFit.
    \item \textbf{Periodicity \& Spectral Power:} Lomb-Scargle Periodogram feature extraction estimating dominant period lengths and peak spectral powers.
\end{itemize}

\paragraph{Self-Supervised Foundation Model Baselines.} 
For self-supervised baselines, we benchmark against astronomical foundation models, specifically \textsc{Astra-CLR} \citep{astraclr} and \textsc{ASTROMER2} \citep{astromer2}, alongside general-purpose time-series architectures, namely \textsc{CHRONOS2} \citep{ansari2025chronos2}. Embeddings for \textsc{ASTROMER2} and \textsc{CHRONOS2} are extracted using the \texttt{embed} module from \texttt{light-curve} \citep{light-curve}, evaluated on continuous $r$-band windows of length $D_r = 600$. For \textsc{Astra-CLR}, we supply multi-band inputs partitioned as $D_g = 250, D_r = 300, D_i = 50$, strictly matching its native pre-training scheme. Downstream classification for all foundation model representations is evaluated on the \texttt{120K-Eval} benchmark following the identical linear probing and weighted $k$-NN protocols established for \texttt{READit} (Section~\ref{sec:exp_setup}).

\paragraph{Downstream Classifier Configurations.}
To ensure reproducible, well-converged, and fair downstream evaluations across all foundation model representations and classical baselines, each classifier was configured using validated, non-exhaustive hyperparameter settings:

\begin{itemize}[leftmargin=*]
    \item \textbf{Multinomial Logistic Regression (Linear Probing):} Trained on standardized frozen embeddings using the \texttt{lbfgs} solver with inverse regularization strength $C = 1.0$, \texttt{class\_weight='balanced'}, and a high iteration ceiling of \texttt{max\_iter=4000} to guarantee full optimization convergence.
    \item \textbf{Weighted $k$-NN Classifier:} Following the established evaluation protocol of \citet{dino}, representations are $\ell_2$-normalized, and cosine similarities are computed using $k = 20$ nearest neighbors with temperature scaling $\tau = 0.07$.
    \item \textbf{Random Forest (Classical Hand-Crafted Feature Baseline):} Configured with \texttt{n\_estimators=200} and \texttt{max\_depth=20}, chosen via cross-validation to provide sufficient tree ensemble depth while preventing empirical overfitting on the tabular features.
\end{itemize}

\begin{figure}[!ht]
  \centering
  \includegraphics[width=0.88\linewidth]{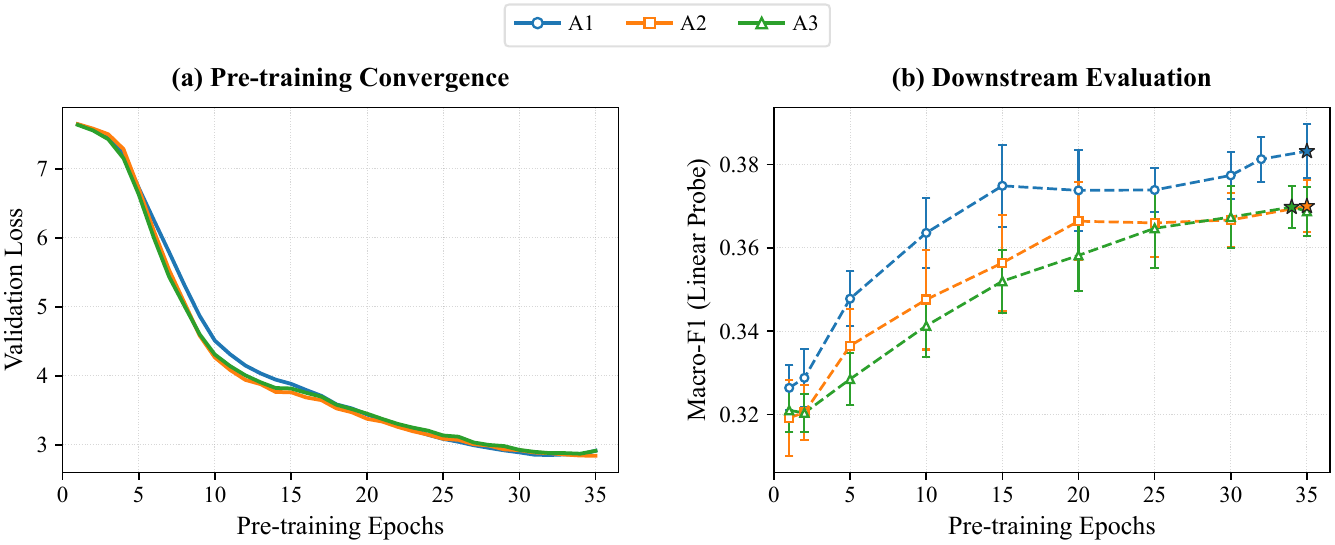}
  \vspace{-2mm}
  \caption{\textbf{Extended Training Dynamics: Suite A (Data Augmentations).} 
  Evaluation on the \texttt{6K-Proxy} benchmark comparing the proposed \texttt{READit} configuration (A1) against removing time-bin masking (A2) and removing photometric noise (A3). \textbf{(Left)} Validation distillation loss. \textbf{(Right)} Downstream Linear Probing Macro-F1. Removing temporal masking or photometric perturbations fails to yield a superior peak Macro-F1. The combined augmentation suite (A1) acts as an essential regularizer, ensuring stable, monotonic convergence.}
  \label{fig:ablation_suite_A}
\end{figure}

\begin{figure}[!h]
  \centering
  \includegraphics[width=0.88\linewidth]{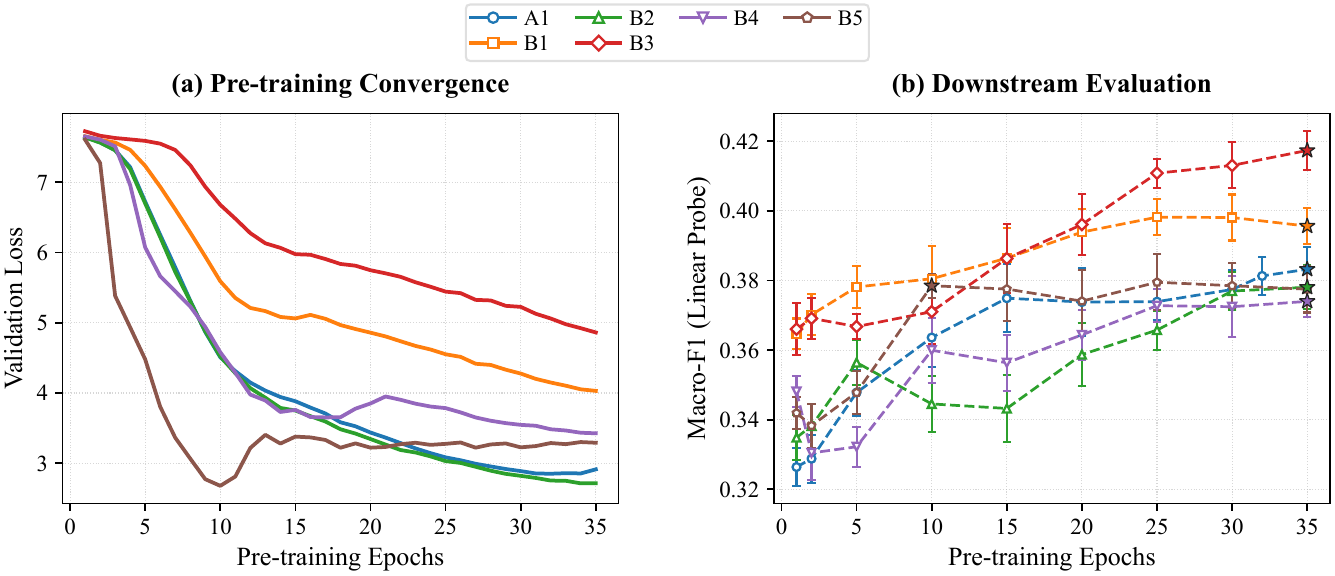}
  \vspace{-2mm}
  \caption{\textbf{Extended Training Dynamics: Suite B (Inductive Biases).} 
  Benchmarking physical grounding against numerical shortcuts on the \texttt{6K-Proxy} dataset. \textbf{(Left)} Validation distillation loss. \textbf{(Right)} Downstream Linear Probing Macro-F1. Replacing continuous MJD with integer indices (B1) or substituting non-linear wavelength projections with linear layers (B3) allows the model to exploit survey-specific cadence regularities, yielding artificially inflated Macro-F1 scores. Furthermore, deterministic global views and 1D masked GAP provide superior training stability compared to stochastic global views (B5) and \texttt{[CLS]} tokens (B4).}
  \label{fig:ablation_suite_B}
\end{figure}

\section{Systematic Ablation Studies and Analysis}
\label{app:ablations}

\subsection{Suite-Level Design Dynamics on the 6K-Proxy Benchmark}
\label{app:ablations_suites}

\begin{figure}[!ht]
  \centering
  \includegraphics[width=0.88\linewidth]{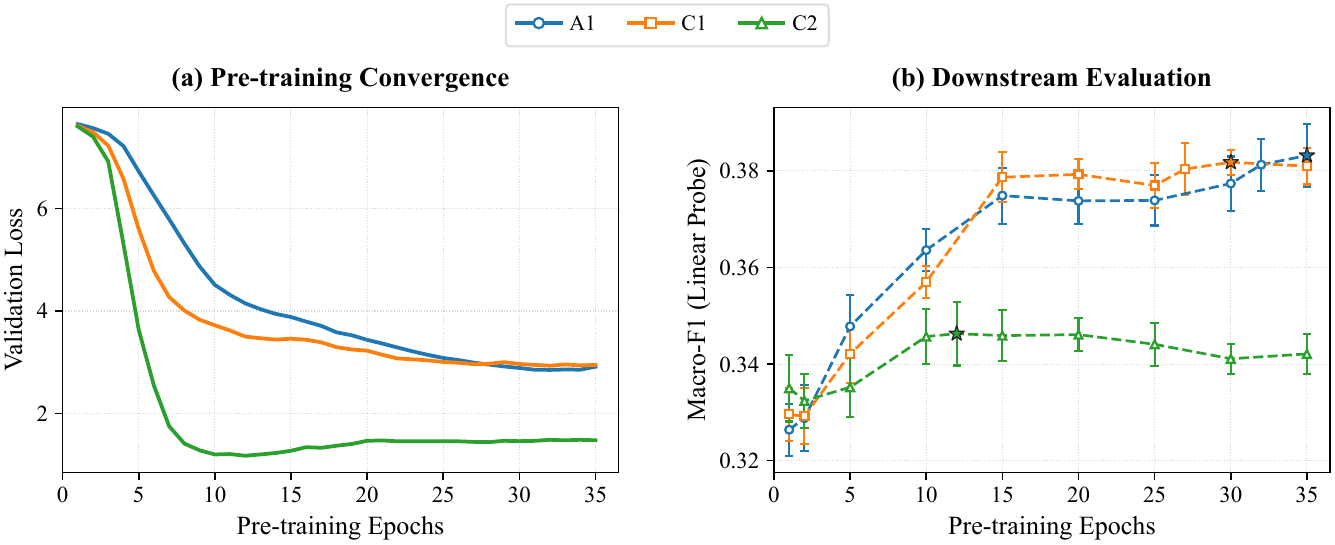}
  \vspace{-2mm}
  \caption{\textbf{Extended Training Dynamics: Suite C (View Complexity).} 
  Impact of multi-crop density on representational capacity on the \texttt{6K-Proxy} dataset. \textbf{(Left)} Validation distillation loss. \textbf{(Right)} Downstream Linear Probing Macro-F1. The conventional 2-view baseline (C2) exhibits early task saturation, hitting an optimization ceiling near Epoch~10. Expanding to 6 views (C1) and 9 views (A1) systematically raises the representation quality ceiling, justifying the 9-view configuration to resolve complex multi-scale temporal dynamics.}
  \label{fig:ablation_suite_C}
\end{figure}

\begin{figure}[!h]
  \centering
  \includegraphics[width=0.88\linewidth]{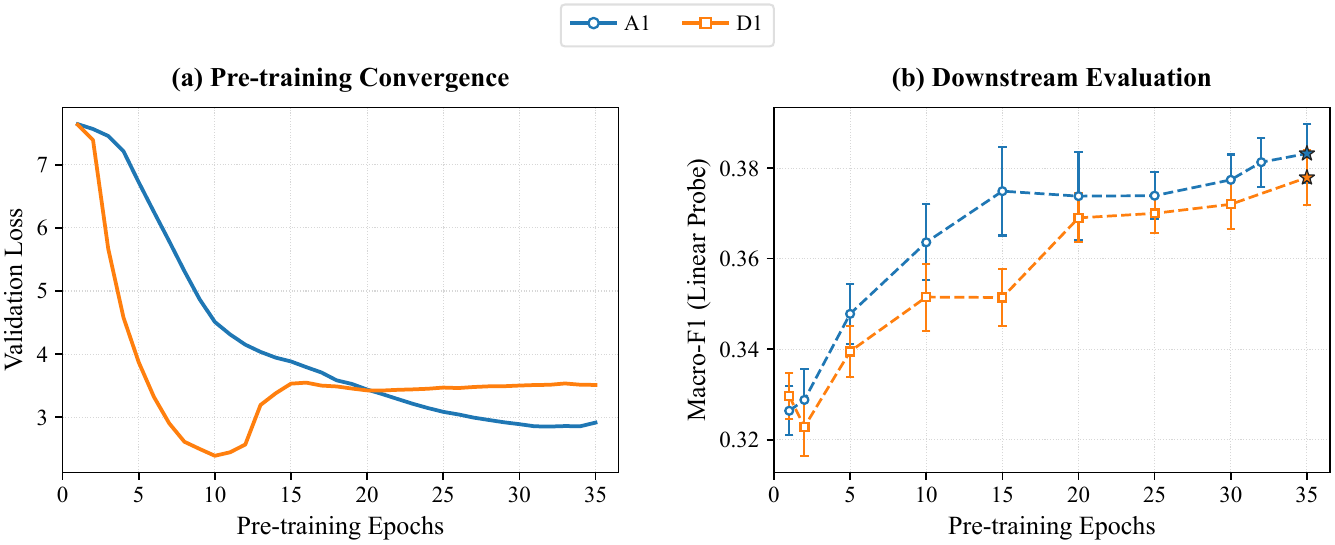}
  \vspace{-2mm}
  \caption{\textbf{Extended Training Dynamics: Suite D (Architectural Scale).} 
  Benchmarking the proposed ``Tiny'' Transformer ($N=4, d_{\text{model}}=256$) against a ``Medium'' Transformer ($N=6, d_{\text{model}}=384$) on the \texttt{6K-Proxy} dataset. \textbf{(Left)} Validation distillation loss. \textbf{(Right)} Downstream Linear Probing Macro-F1. Scaling model capacity (D1) induces over-parameterization, causing early divergence in the validation loss without a corresponding peak in Macro-F1. This confirms that our compact 4-layer backbone is optimally calibrated for the astronomical manifold.}
  \label{fig:ablation_suite_D}
\end{figure}

To systematically dissect the contribution of each design component, we benchmarked candidate configurations across four empirical suites on the \texttt{6K-Proxy} dataset (Table~\ref{tab:ablations}). In Figures~\ref{fig:ablation_suite_A}--\ref{fig:ablation_suite_D}, we present the epoch-by-epoch optimization dynamics across all suites, tracking validation distillation loss alongside downstream Linear Probing Macro-F1 across 35 epochs.

\subsection{Architectural Comparison Against Supervised Baselines}
\label{app:ablations_supervised}

\begin{figure}[!ht]
  \centering
  \includegraphics[width=0.88\linewidth]{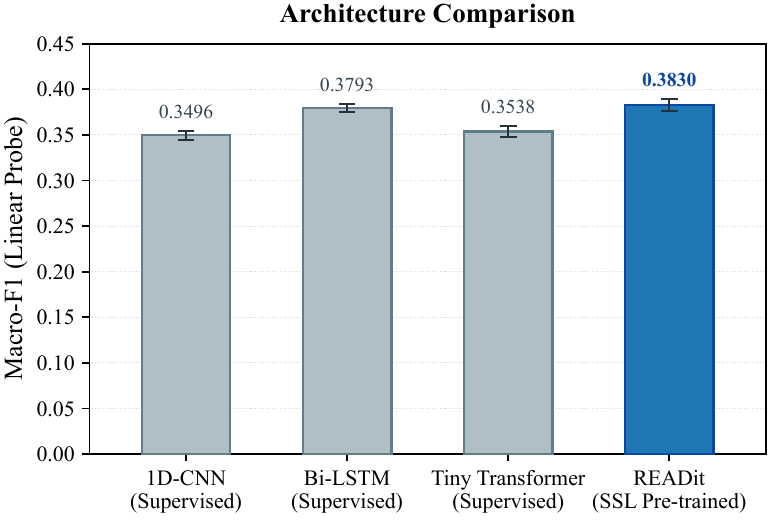}
  \vspace{-2mm}
  \caption{\textbf{Supervised Architectural Baselines vs. SSL Pre-training.} Downstream classification performance of supervised models trained from scratch compared against frozen representations from \texttt{READit}, evaluated on the \texttt{6K-Proxy} dataset. \texttt{READit} achieves superior representation quality ($0.3830 \pm 0.0055$ Macro-F1), outperforming the strongest supervised baseline (Bi-LSTM, $0.3793 \pm 0.0043$). Error bars represent bootstrapped standard deviations over 50 resamples.}
  \label{fig:ablation_suite_arch_comp}
\end{figure}

To evaluate whether self-supervised pre-training provides fundamental advantages over standard supervised models, we pre-trained \texttt{READit} on the \texttt{6K-Proxy} dataset and benchmarked it against supervised 1D-CNN, Bi-LSTM, and Transformer architectures trained from scratch on the identical data. As illustrated in Figure~\ref{fig:ablation_suite_arch_comp}, self-supervised representations outperform all supervised baselines trained from scratch, highlighting the value of label-free pre-training on irregular time-series.

\begin{figure}[!t]
  \centering
  \includegraphics[width=0.88\linewidth]{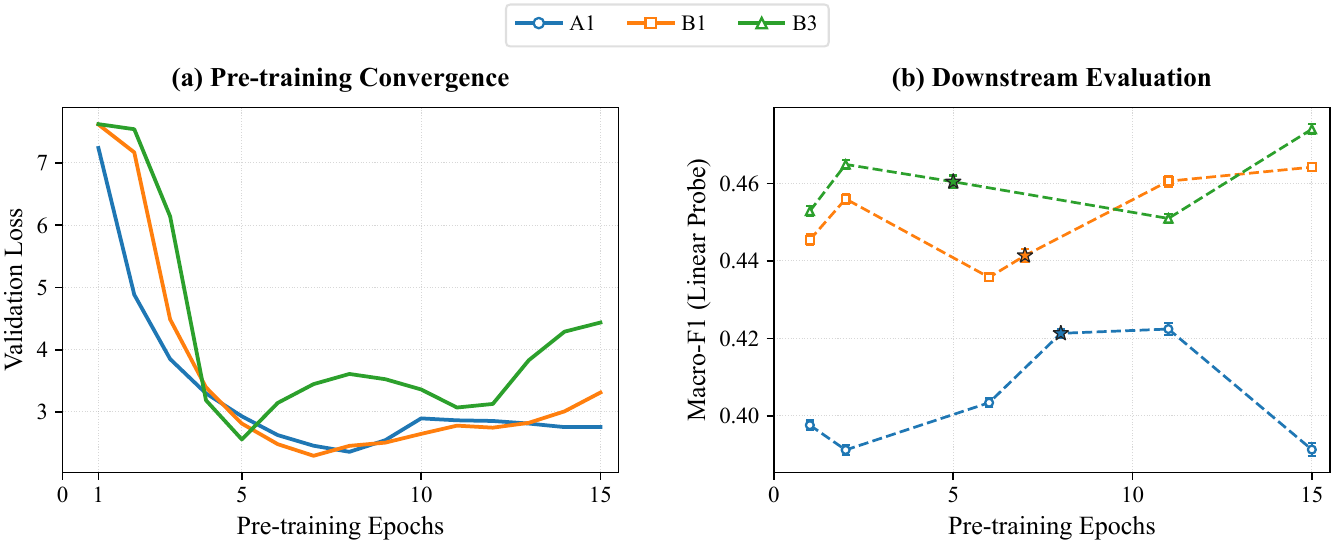}
  \vspace{-2mm}
  \caption{\textbf{Extended Training Dynamics: Proposed Architecture vs. Shortcut Runners-Up.} 
  Epoch-by-epoch dynamics (Epochs 1--15) comparing the proposed \texttt{READit} configuration (A1) against shortcut runners-up: Integer Index PE (B1) and Linear Layer for Filters (B3), pre-trained on \texttt{26K-Proxy} and evaluated on \texttt{120K-Eval}. \textbf{(Left)} Validation distillation loss. \textbf{(Right)} Downstream Linear Probing Macro-F1. For B1 and B3, downstream performance peaks after the validation loss basin, rendering automated early-stopping unviable. In contrast, the proposed A1 configuration exhibits strict alignment between the loss minimum and peak representation quality at $\sim$Epoch 8.}
  \label{fig:ablation_suite_E}
\end{figure}

\subsection{Scale Validation and the Shortcut Learning Hypothesis}
\label{app:ablations_shortcuts}

\begin{figure}[!h]
  \centering
  \includegraphics[width=\linewidth]{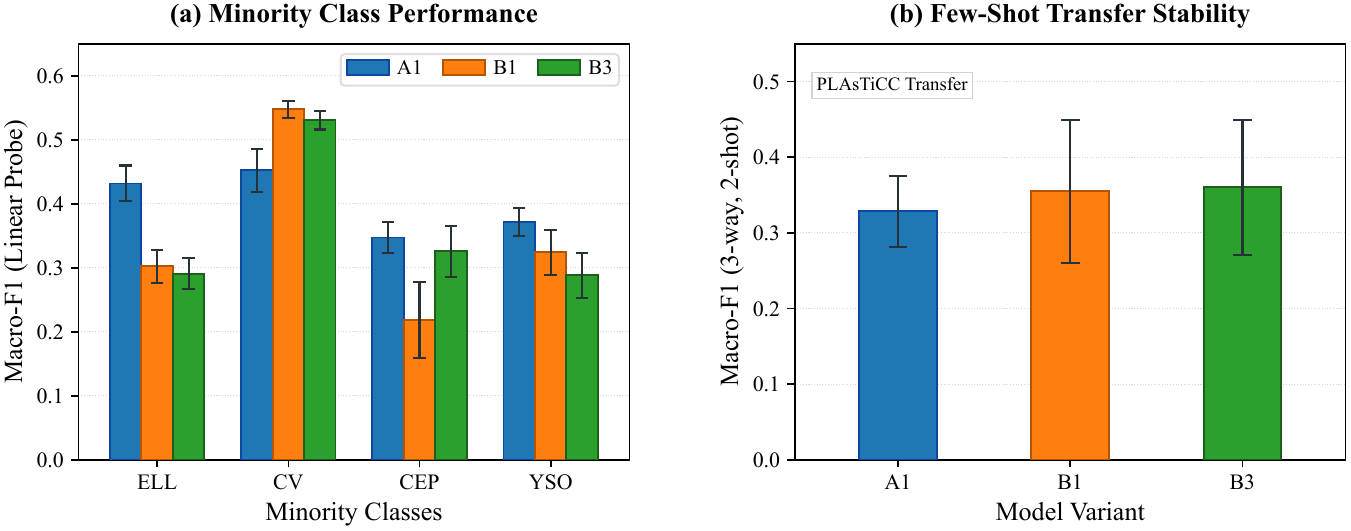}
  \vspace{-2mm}
  \caption{\textbf{Generalization and Stability: Proposed Architecture vs. Shortcut Runners-Up.} 
  Evaluating configuration A1 against shortcut runners-up B1 (Integer Index PE) and B3 (Linear Layer for Filters). 
  \textbf{(a) Minority Class Fidelity:} Pre-trained on the imbalanced \texttt{26K-Proxy} dataset and evaluated on \texttt{120K-Eval}. While runners-up overfit to majority-class statistics, A1 maintains superior fidelity on extreme minority classes ($<2\%$ of the sample), preventing representation collapse. 
  \textbf{(b) Cross-Survey Transfer Stability:} 3-way, 2-shot prototypical evaluation on simulated LSST (PLAsTiCC) data over 100 random episodes. The proposed configuration (A1) exhibits significantly tighter variance and superior out-of-distribution stability.}
  \label{fig:minority_and_transfer_analysis}
\end{figure}

To validate architectural choices prior to large-scale pre-training, we evaluated the proposed model (A1) against the top-scoring ablation runners-up from Suite B---Integer Index Positional Encodings (B1) and Linear Layer for Filters (B3)---using the imbalanced \texttt{26K-Proxy} dataset for pre-training. 

While B1 and B3 achieved marginally higher Macro-F1 scores evaluated on the balanced \texttt{120K-Eval} benchmark (Table~\ref{tab:ablations}), our scaling analysis reveals this to be an artifact of \textit{shortcut learning}. As shown in Figure~\ref{fig:ablation_suite_E}, the downstream Macro-F1 of B1 and B3 continues to drift upward even as validation loss diverges, breaking the early-stopping alignment essential for self-supervised training. 

Furthermore, evaluating these models on extreme minority classes ($<2\%$ of the dataset) and on cross-survey transfer to simulated LSST observations (PLAsTiCC) reveals severe performance degradation for both B1 and B3 (Figure~\ref{fig:minority_and_transfer_analysis}). This confirms that runners-up achieve inflated overall scores by overfitting to majority-class cadences at the expense of rare physical phenomena. In contrast, configuration A1 enforces continuous physical grounding via continuous MJD encodings and non-linear filter projections, preserving minority-class fidelity and ensuring robust out-of-distribution transferability.

\section{Latent Space Topology and UMAP Visualizations}
\label{app:umap_visualizations}

\subsection{Global Manifold of In-Distribution Variability (2.6M-Full Dataset)}
\label{app:umap_indistribution}

\begin{figure}[!ht]
  \centering
  \includegraphics[width=0.88\linewidth]{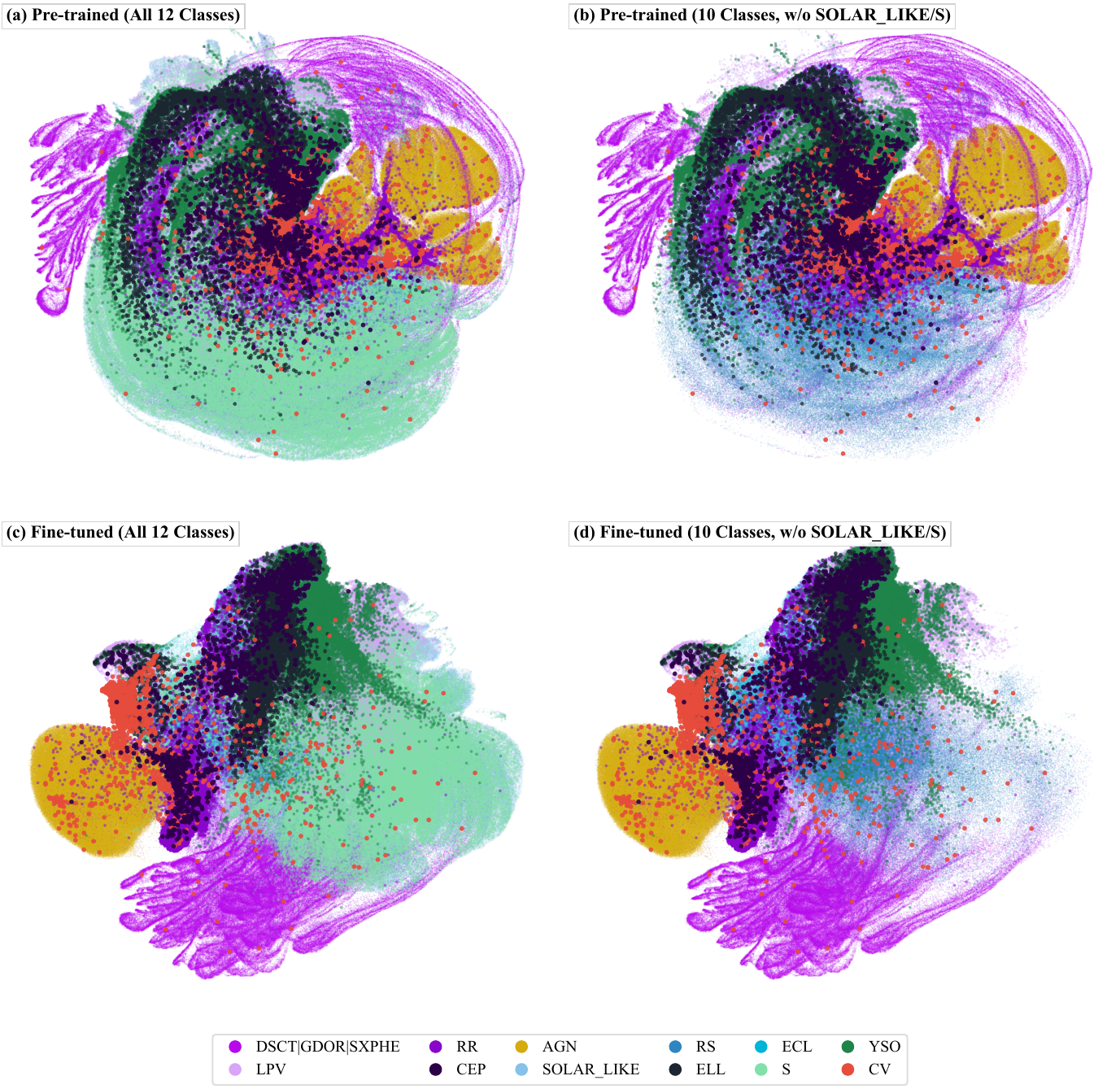}
  \vspace{-2mm}
  \caption{\textbf{UMAP projections of latent representation geometry before and after fine-tuning.} 
  \textbf{(a) Pre-trained (All 12 Classes):} Frozen 2D latent space extracted from \texttt{READit} pre-trained on \texttt{2.6M-Full}. 
  \textbf{(b) Pre-trained (10 Classes):} Feature distribution excluding the two dominant variability classes (\texttt{SOLAR\_LIKE}, $30.50\%$, and \texttt{S}, $6.19\%$), unmasking fine-grained clustering and topological structure among minority classes. 
  \textbf{(c) Fine-tuned (All 12 Classes):} Latent geometry following partial fine-tuning with $40,000$ labels, exhibiting tightened intra-class compactness and enlarged inter-class margin separation. 
  \textbf{(d) Fine-tuned (10 Classes):} Partially fine-tuned manifold likewise excluding the two dominant classes (\texttt{SOLAR\_LIKE} and \texttt{S}), demonstrating sharpened decision boundaries and tightly grouped clusters even among scarce variability types.}
  \label{fig:umap-emb}
\end{figure}

To qualitatively assess the geometry of the learned latent manifold, Figure~\ref{fig:umap-emb} presents 2D UMAP projections of the feature space before and after partial fine-tuning.

\subsection{Latent Disentanglement of Unseen Out-of-Distribution Sources}
\label{app:umap_ood}

\begin{figure}[!ht]
  \centering
  \includegraphics[width=0.88\linewidth]{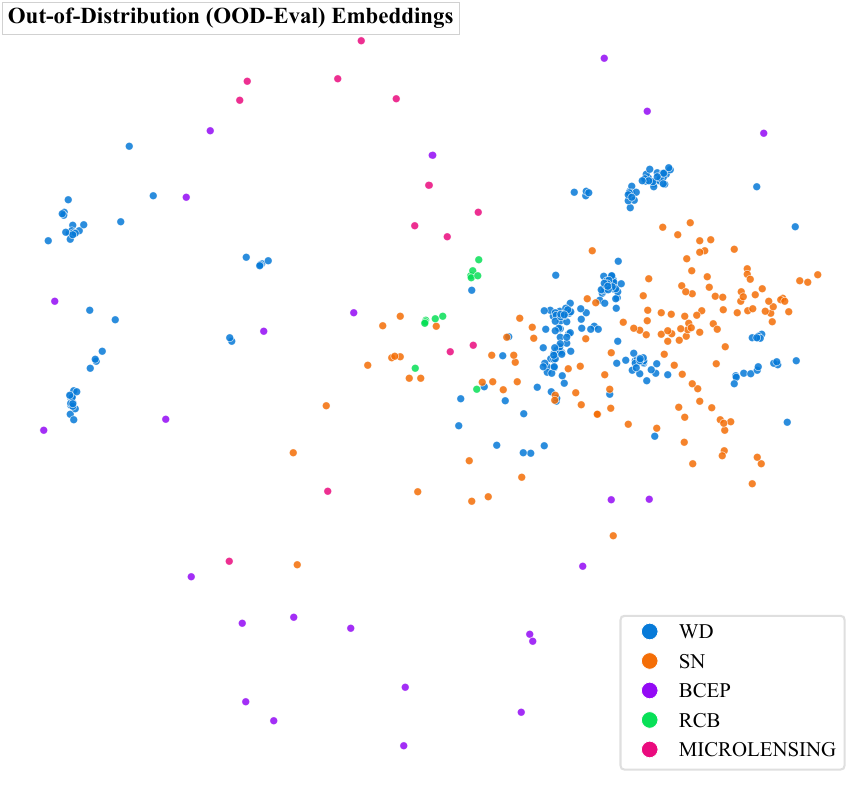}
  \vspace{-2mm}
  \caption{\textbf{Zero-shot feature projection of Out-of-Distribution (\texttt{OOD-Eval}) classes.} 
  2D UMAP projections of unseen astronomical variability classes and explosive transient phenomena (\texttt{BCEP}, \texttt{MICROLENSING}, \texttt{RCB}, \texttt{SN}, and \texttt{WD}) mapped into the frozen feature space of pre-trained \texttt{READit}. Despite receiving zero supervision on these specific categories during pre-training on \texttt{2.6M-Full}, the self-distillation objective naturally partitions these classes according to temporal morphology and multi-band photometric coherence, demonstrating strong representation transferability.}
  \label{fig:umap-emb-ood}
\end{figure}

Figure~\ref{fig:umap-emb-ood} illustrates the zero-shot representation geometry when projecting unseen out-of-distribution classes into the \texttt{READit} frozen feature space.

\end{appendix}
\end{document}